%% file: main.tex
\documentclass[aps,pre,reprint,nofootinbib,floatfix]{revtex4-2}
\usepackage[T1]{fontenc}
\usepackage[utf8]{inputenc}
\usepackage{lmodern}
\ifdefined\IfFormatAtLeastTF
  \usepackage{array}[=2016-10-06]
\else
  \usepackage{array}
\fi
\usepackage{amsmath,amssymb,tabularx,booktabs,graphicx,xcolor}
\usepackage{tikz}
\usepackage[hidelinks,bookmarks=false]{hyperref}
\newcommand{\states}{\mathcal S}
\newcommand{\inputs}{\mathcal X}
\newcommand{\outputs}{\mathcal Y}
\newcommand{\G}{\mathcal G}
\newcommand{\GU}{\mathcal G_{\mathrm U}}
\newcommand{\GSC}{\mathcal G_{\mathrm{SC}}}
\newcommand{\GTM}{\mathcal G_{\mathrm{TM}}}
\newcommand{\GCSC}{\mathcal G_{\mathrm{CSC}}}
\newcommand{\EY}{\mathcal E_Y}
\newcommand{\EZ}{\mathcal E_Z}
\newcommand{\Egain}{\mathcal E_{\mathrm{gain}}}
\newcommand{\EYL}[1][L]{\EY^{(#1)}}
\newcommand{\EZL}[1][L]{\EZ^{(#1)}}
\newcommand{\EgainL}[1][L]{\Egain^{(#1)}}

\begin{document}

\raggedbottom
\title{Predictive Information Beyond Output Statistics}
\author{Hon Wai Lau}
\affiliation{Okinawa Institute of Science and Technology Graduate University, Onna-son, Okinawa 904-0495, Japan}
\date{\today}

\begin{abstract}
In many physical systems, we can reduce our uncertainty about future observations by observing past outputs.
This reduction is measured by the mutual information between past and future observations, known as predictive information.
How much additional predictive information would we gain by recording the inputs alongside the outputs, and how much observation time could we save?
We exhaustively enumerate transition structures in selected families of finite-state devices with independent inputs.
Across the catalogue, we identify many groups of distinct structures with identical output statistics at every observation length but different gains.
A single device can produce identical output statistics for all input distributions while the gain can change.
Even when output-only and joint observers have the same full predictive information, recording inputs can still shorten the observation time and even prevent it from diverging.
When the input distribution is adjusted or the response probabilities are perturbed, full predictive information can jump even though its finite-window counterpart varies continuously.
Near such a jump, the opposing effects of different inputs on the output statistics can nearly cancel.
From outputs alone, resolving the residual difference $\epsilon$ in state-dependent output probabilities takes time of order $\epsilon^{-2}$.
Recording inputs can avoid this cancellation, keeping the observation time bounded.
\end{abstract}
\maketitle

\section{Introduction}

\begin{figure}[t]
\centering
\resizebox{0.88\columnwidth}{!}{%
\input{figures/illustrate_stochastic_io_information.tex}%
}
\caption{Two observation records of the same stochastic input-output process.
(a) Inputs and outputs are divided into past and future at the boundary between $t-1$ and $t$.
The illustrated system receives $X_t$, produces $Y_t$, and updates its internal state from $S_t$ to $S_{t+1}$.
(b) Observer $Y$ (left) records only the outputs, and observer $Z$ (right) records both inputs and outputs.
Here $\EY$ and $\EZ$ denote predictive information for $Y$ and $Z$ respectively, and $\Egain=\EZ-\EY$ denotes input-record gain.
}
\label{fig:observation-records}
\end{figure}
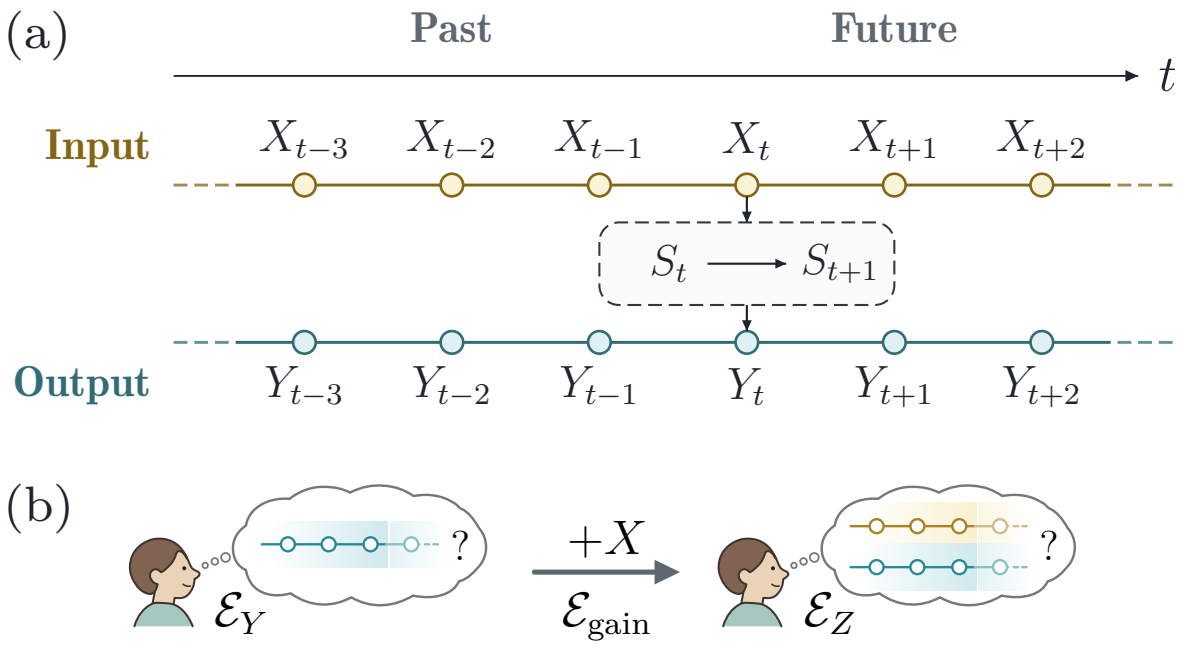

In many areas of science, we study physical systems by observing their outputs over time.
In some cases, we can also observe the inputs and, in experiments, control them.
By studying statistical patterns in these sequences of observations [Fig.~\ref{fig:observation-records}(a)], we can better understand how the system behaves and predict its future outputs.
Which quantities are accessible depends on the nature of the system and the experimental setup.
We consider two observers of the same physical system as in Fig.~\ref{fig:observation-records}(b).
Observer $Y$ has access only to the outputs, as in some studies of Brownian motion \cite{li2010}, seismic waves \cite{shapiro2005}, and solar oscillations \cite{duvall1993}.
Observer $Z$ can record both inputs and outputs, as is common in quantum measurement experiments \cite{brunner2014,weihs1998,leupold2018}, studies of visual coding \cite{bialek1991,palmer2015}, and reinforcement learning \cite{sutton2018}.

How much can we predict about the future from past observations?
A classic example dates back to the early days of information theory.
Shannon \cite{shannon1951} studied how well readers could predict the next letter in an English text from the preceding letters.
More generally, we can ask how much information the past provides about an entire sequence of future observations.
Subsequent studies examined how this information depends on measurement resolution \cite{shaw1984,marzen2015} and how it relates to the complexity of physical systems \cite{grassberger1986a,grassberger1986b,crutchfieldfeldman1997,crutchfieldyoung1989,shalizi2001}.
This quantity is commonly referred to as \textit{predictive information} \cite{bialektishby1999,bialek2001}.
Predictive information and related measures have been investigated in human language \cite{futrellhahn2026}, nonequilibrium thermodynamics \cite{still2012}, molecular sensing \cite{marzen2020}, and reinforcement learning \cite{lee2023}.

Predictive information measures how much, on average, knowing the past reduces our uncertainty about the future \cite{bialek2001,coverthomas2006}.
Observer $Y$ in Fig.~\ref{fig:observation-records}(b) uses past outputs to predict future outputs.
Observer $Z$ uses past input-output pairs to predict future pairs.
Even when the next output is unpredictable on its own, the joint past can tell us how the system will respond to the next input \cite{barnett2015,thompson2017}.
For each stationary record, we quantify predictive information by the mutual information between its entire past and future \cite{crutchfieldfeldman2003,laugrassberger2013}.
We denote this quantity by $\EY$ for the outputs alone and by $\EZ$ for the input-output pairs.
For a given input distribution, the probabilities of all output sequences determine $\EY$ exactly.
Do they also determine $\EZ$?

To assess the value of recording the inputs, we ask how often the joint record carries more predictive information than the outputs alone and by how much.
We call the difference $\Egain=\EZ-\EY$ the \textit{input-record gain}.
The data-processing inequality \cite{coverthomas2006} guarantees that the gain is nonnegative.
Even if the system ignores its inputs, the gain can be positive simply because past inputs help predict future ones.
To exclude this contribution, we draw each input independently from a fixed distribution.
A past input then tells us nothing about future inputs, yet it can still help us predict a later response \cite{james2016,barnett2015}.

When planning a series of observations, we need to consider what we can record and how long we need to observe.
In each record, we use past and future blocks of equal length as in Fig.~\ref{fig:observation-records}(a) to examine how predictive information grows with observation time \cite{bialek2001,martius2015}.
For a given observation time, we measure how much additional predictive information the joint record provides.
For a given level of predictive information that both observers can reach, we measure how much time observer $Z$ saves.

An experimenter typically cannot set up a physical system perfectly as intended.
Small deviations can alter the system's response probabilities \cite{ghafari2025}.
For example, a pattern previously visible only in the joint record may become weakly detectable in the outputs alone.
We investigate whether a change that barely affects predictive information in a short record can have a large effect in a long one.

An experimenter can also adjust inputs to the system.
Changing the experimental conditions can help distinguish systems whose output statistics initially agree \cite{kienker1989,lucente2022}.
In our setting, varying the input distribution can also change the predictive information in each record.
Observer $Y$ may know how the inputs were chosen in each experiment without knowing which input accompanied each response.
We ask how much this observer can learn about the gain in the original experiment by comparing output statistics across experiments.

To make these comparisons systematically, we separate the allowed transitions from their probabilities and construct a catalogue of distinct transition structures (Sec.~\ref{sec:formulation}).
The catalogue lets us assess how common a positive gain is and test whether the output statistics determine the gain (Sec.~\ref{sec:memory}).
In Sec.~\ref{sec:memory-controls}, we examine how sensitive the gain and the required observation time are to small changes in the device's response probabilities.
In Sec.~\ref{sec:input-driving}, we then vary the input distribution while keeping the device fixed.

\section{Predictive information and stochastic models}
\label{sec:formulation}

\subsection{Observation records and predictive information}
\label{sec:memory-observables}

At each discrete time $t$, we record either the output $Y_t$ alone or the input-output pair $Z_t=(X_t,Y_t)$ (Fig.~\ref{fig:observation-records}).
In this work, $X_t$ and $Y_t$ take values in finite alphabets $\inputs$ and $\outputs$ of sizes $a,b\geq1$, respectively.
For the stationary process considered here, let $P_Y$ and $P_Z$ denote the output law and the joint input-output law, respectively.
For any finite window of length $L=|\mathbf x|=|\mathbf y|$, $P_Z(\mathbf x,\mathbf y)$ is the probability of observing input word $\mathbf x$ and output word $\mathbf y$ together.
Recording only the outputs gives $P_Y(\mathbf y)=\sum_{\mathbf x\in\inputs^L}P_Z(\mathbf x,\mathbf y)$.
In what follows, $V$ denotes either observation record, $Y$ or $Z$.

We divide $V$ at $t=0$ into its past $\overleftarrow{V}=(\ldots,V_{-2},V_{-1})$ and its future $\overrightarrow{V}=(V_0,V_1,\ldots)$.
We define the predictive information $\mathcal E_V$ of a stationary record $V$ as the mutual information between its entire past and future \cite{laugrassberger2013}.
This quantity is also known as the past-future mutual information \cite{riecherscrutchfield2018}, or the excess entropy \cite{crutchfieldfeldman2003,suen2022}.
For the two observers this gives the output and joint predictive information $\EY$ and $\EZ$, respectively.
For a stationary record, $\mathcal E_V=0$ if and only if the observations are independent and identically distributed (IID).

We refer to the predictive information gain from recording the inputs as the \emph{input-record gain}.
When both $\EY$ and $\EZ$ are finite, we define this gain by
\begin{equation}
\Egain=\EZ-\EY\geq0.
\label{eq:record-gap}
\end{equation}
By the data-processing inequality, discarding the inputs from both the past and the future cannot increase the mutual information between them.
The two observers see the same outputs, but only observer $Z$ records the inputs in both halves of the record.
Both $\EY$ and $\EZ$ depend only on their respective observation laws, not on the underlying physical realization.
Two systems with the same $P_Y$ therefore have the same $\EY$, but their joint records can have different $\EZ$.

How much of this predictive information is accessible with only $L$ observations from the past and $L$ from the future?
Let the observed blocks be $V_{-L:0}$ and $V_{0:L}$, where $V_{i:j}=(V_i,\ldots,V_{j-1})$.
Each block has entropy $H_L(V)=-\sum_{|\mathbf v|=L}P_V(\mathbf v)\log_2P_V(\mathbf v)$ and the two blocks together have entropy $H_{2L}(V)$.
The finite-window predictive information and its infinite-window limit are \cite{martius2015}
\begin{subequations}
\label{eq:block-excess}
\begin{align}
\mathcal E_V^{(L)}&=I(V_{-L:0}:V_{0:L})=2H_L(V)-H_{2L}(V),
\label{eq:finite-window-excess}\\
\mathcal E_V&=I(\overleftarrow V:\overrightarrow V)=\lim_{L\to\infty}\mathcal E_V^{(L)} .
\label{eq:infinite-window-limit}
\end{align}
\end{subequations}
Each $\mathcal E_V^{(L)}$ is nondecreasing in $L$ and bounded above by $\mathcal E_V$.
The finite-window gain is
\begin{subequations}
\begin{equation}
\EgainL=\EZL-\EYL\geq0.
\label{eq:finite-record-gap}
\end{equation}
When both $\EY$ and $\EZ$ are finite, this difference converges to $\Egain$ and can decrease as the window grows.
Even when $\EY=\EZ$, recording the inputs can shorten the window needed to reach a given level of predictive information.
For an attainable target $e$ in bits, let $L_V^{(e)}$ be the smallest number of observations per side for which $\mathcal E_V^{(L)}\geq e$.
If no finite window reaches $e$, we set $L_V^{(e)}=\infty$.
Since both $\EYL$ and $\EZL$ are nondecreasing in $L$, we have
\begin{equation}
\EYL\leq\EZL\;(\forall L)
\quad\Longleftrightarrow\quad
L_Z^{(e)}\leq L_Y^{(e)}\;(\forall e>0).
\label{eq:observation-length-order}
\end{equation}
\end{subequations}

Predictive information is a property of the observation law, independent of how an observer extracts or estimates it.
The observation length $L$ specifies the size of each window and should be distinguished from the amount of experimental data needed to estimate the mutual information between the two windows.

We draw each input from the same distribution $\boldsymbol q$, independently of all previous inputs and outputs.
For such exogenous IID inputs $\boldsymbol q$, $\EZ$ equals the channel excess entropy \cite{barnett2015,kechrimparis2025}.
The inputs themselves have zero predictive information, $\mathcal E_X=0$, yet recording them alongside the outputs can add predictive information, $\Egain>0$.

\subsection{Classical finite-state models}
\label{sec:weighted-example}

To study how the device and the input distribution shape $P_Y$ and $P_Z$, we use classical finite-state models.
The internal state $S_t$ takes values in $\states=\{s_0,\ldots,s_{n-1}\}$, with $n\geq1$.
We assume that the state model has the Markov property, so the conditional distribution of the output and next state depends only on the current state and input \cite{shannon1948}.
This distribution is the transition kernel
\begin{equation}
P(s',y\mid s,x)
 =P(S_{t+1}=s',Y_t=y\mid S_t=s,X_t=x).
\label{eq:kernel}
\end{equation}

We assume a time-independent transition kernel.
At each step, we draw $X_t$ from $\boldsymbol q=(q_x)_{x\in\inputs}$ independently of the current state $S_t$ and the entire past.
Unless stated otherwise, $q_x=P(X_t=x)>0$ for every $x\in\inputs$.
We denote the uniform input distribution by $\boldsymbol q_{\mathrm u}=(1/a,\ldots,1/a)$.
Averaging the kernel over inputs and summing over outputs gives the state transition matrix $T_{ss'}=\sum_{x,y}q_x\,P(s',y\mid s,x)$.
We draw the initial state from a stationary distribution $\pi$ satisfying $\pi T=\pi$, so the observation process is stationary~\cite{thompson2017}.

Let $S_0$ denote the internal state at the boundary between past and future (Fig.~\ref{fig:observation-records}), just before the device receives input $X_0$.
For either observation record $V=Y$ or $Z$, the Markov property and exogenous IID inputs $\boldsymbol q$ give
\begin{equation}
\overleftarrow V\longrightarrow S_0\longrightarrow\overrightarrow V.
\label{eq:boundary-markov-chain}
\end{equation}
Given $S_0$, the past provides no further information about the future.
\emph{However, the observers here have no direct access to $S_0$}.
By the data-processing inequality, the entropy of $S_0$ bounds the predictive information in either record \cite{crutchfield2010}.
\begin{equation}
0\leq\EY\leq\EZ\leq H(\pi)\leq\log_2 n,
\label{eq:constraint}
\end{equation}
where $H(\pi)=-\sum_s\pi(s)\log_2\pi(s)$ is the stationary internal-state entropy of the model.
Both $\EY$ and $\EZ$ are therefore finite.
For either record, $\mathcal E_V=H(\pi)$ exactly when its past and its future each determine $S_0$ with certainty.
A different model may reproduce the same input-output behavior with a lower internal-state entropy.

We now focus on \emph{unifilar} models.
For a given state $s$ and input $x$, the output may be probabilistic, but each possible output $y$ determines a unique next state.
The partial update map $\delta:\states\times\inputs\times\outputs\longrightarrow\states\cup\{\bot\}$ specifies the next state in each slot $(s,x,y)$ of the transition table, with $\bot$ denoting an absent transition.
An entry with destination $s'$ gives an edge from $s$ to $s'$ labeled by $(x,y)$ in the transition graph.
We use $\delta$ for the map, its table, and its graph.
Let $\boldsymbol p=(p(y\mid s,x))_{s,x,y}$ denote the one-step conditional output probabilities.
The transition kernel then factorizes as
\begin{equation}
P(s',y\mid s,x)=p(y\mid s,x)\,
             \mathbf1[\delta(s,x,y)=s'].
\label{eq:factorization}
\end{equation}
Here \(\mathbf 1[\cdot]\) denotes the indicator function.
The map $\delta$ specifies which transitions are possible and where they lead, while $\boldsymbol p$ assigns their probabilities \cite{gaines1977,strelioff2014,aguirre2018}.

For each state and input, the weights must form a probability distribution.
We define the edges of the transition graph to be the transitions with positive weight, so
\begin{subequations}
\label{eq:weights}
\begin{gather}
p(y\mid s,x)\geq0,\qquad
\sum_{y\in\outputs}p(y\mid s,x)=1,
\label{eq:weight-normalization}\\
p(y\mid s,x)>0\quad\Longleftrightarrow\quad
\delta(s,x,y)\ne\bot .
\label{eq:weight-support}
\end{gather}
\end{subequations}
When varying only the weights, the graph structure remains unchanged as long as positive weights remain positive and zero weights remain zero.
If an edge weight reaches zero, the edge disappears.

Given the update map $\delta$, an initial state $S_0=s$, and a prescribed input word $\mathbf x$ of length $L$, each allowed output word $\mathbf y$ determines a unique state path through \mbox{$s_{t+1}=\delta(s_t,x_t,y_t)$}.
The response law from state $s$ gives the probability of $\mathbf y$ as the product of the one-step probabilities along this path \cite{thompson2017}:
\begin{equation}
P_{\boldsymbol p}(\mathbf y\mid s,\mathbf x)
 =\prod_{t=0}^{L-1}p(y_t\mid s_t,x_t).
\label{eq:path}
\end{equation}
All other output words have probability zero.
With outputs alone, several state paths may be compatible with the same record even when the initial state is known.

Averaging over the initial state with stationary distribution $\pi$ gives the response law $P_{\pi,\boldsymbol p}(\mathbf y\mid\mathbf x)=\sum_s\pi(s)P_{\boldsymbol p}(\mathbf y\mid s,\mathbf x)$.
For IID inputs drawn from $\boldsymbol q$, the joint word probability is
\begin{equation}
P_Z(\mathbf x,\mathbf y)
 = P_{\pi,\boldsymbol p}(\mathbf y\mid\mathbf x)
    \prod_{t=0}^{L-1}q_{x_t}.
\label{eq:stationary-word-laws}
\end{equation}
Summing over input words gives $P_Y(\mathbf y)$ as in Sec.~\ref{sec:memory-observables}.
Even for a fixed device, changing $\boldsymbol q$ can change $P_Y$ both through the input-word probabilities and through the stationary state distribution $\pi$.

We can vary the weights $\boldsymbol p$ at fixed $(\delta,\boldsymbol q)$ or the input distribution $\boldsymbol q$ at fixed $(\delta,\boldsymbol p)$.

\begin{table*}[t]
\caption{Properties of stochastic input-output state models and their transition rules.\hfill}
\label{tab:rules}
\small\centering
\renewcommand{\hline}{\noalign{\vskip2.5pt{\color{black!25}\hrule height0.25pt}\vskip2.5pt}}
\begin{tabularx}{\textwidth}{@{}>{\raggedright\arraybackslash}p{0.34\textwidth}>{\raggedright\arraybackslash}X@{}}
\toprule
Property & Meaning\\
\midrule
1.\quad Partial unifilarity & Given the state, input and output, the next state is unique if the transition exists.\\
\hline
2.\quad State-permutation invariance & Relabeling only the internal states preserves the input-output behavior.\\
\hline
3.\quad Input-enabledness & Every input has at least one possible output at every state.\\
\hline
4.\quad Combined strong connectivity & Every state can reach every other when input and output labels are ignored.\\
\hline
5.\quad Uniform-weight predictive minimality & Under conditional uniform weights, each state has a distinct response law.\\
\hline
6.\quad Complete transition table & Every state-input-output combination has a specified next state.\\
\bottomrule
\end{tabularx}
\end{table*}

\subsection{Graph families and enumeration}
\label{sec:families}

To study how transition structure affects predictive information in the output and joint records, we construct a catalogue of distinct graphs and compare them under a common weighting rule and input distribution.
Table~\ref{tab:rules} summarizes the properties used to define the graph families.
Our main comparison includes all strongly connected, input-enabled graphs.

\paragraph*{\textbf{State-permutation invariance.}}
Two transition tables represent the same graph if they differ only by a permutation of the internal states, with input and output symbols held fixed (Appendix~\ref{app:ccp-encoding}).
Applying the same state permutation to the weights and the initial state distribution preserves the response law.
We use $\G$ for the family of all partial unifilar graphs at fixed $(n,a,b)$, with one representative per state-isomorphism class.

\begin{figure}[t]
\centering
\includegraphics[width=\columnwidth]{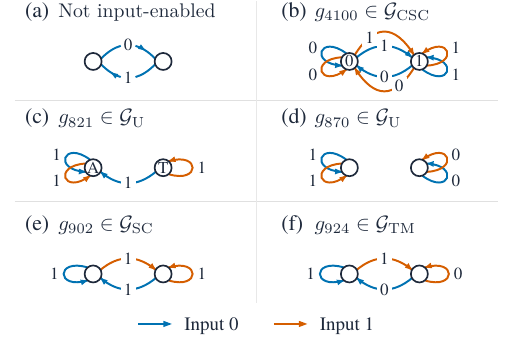}
\caption{
Two-state transition graphs with binary inputs and outputs.
Blue and orange arrows indicate inputs 0 and 1, respectively.
The numbers on the edges denote outputs.
}
\label{fig:minimality}
\end{figure}

\paragraph*{\textbf{Input-enabledness.}}
An input-enabled device can produce an output for every input in every state.
For each state $s$ and input $x$, let $d(s,x)$ be the number of possible outputs.
By unifilarity, $d(s,x)$ also counts the outgoing edges from $s$ with input label $x$.
The input-enabled family $\GU$ consists of the graphs in $\G$ with $d(s,x)\geq1$ for every state and input, as required by Eq.~\eqref{eq:weights}.
In Fig.~\ref{fig:minimality}(a), the two states can reach each other using input 0, yet neither can produce an output for input 1.

For an input-enabled graph, the total number of edges is $m=\sum_{s,x}d(s,x)$, with $na\leq m\leq nab$.
At the lower bound $m=na$, each state-input pair determines exactly one output and one successor with certainty, giving a deterministic Mealy transition graph \cite{mealy1955}.
The graph in Fig.~\ref{fig:minimality}(b) attains the upper bound.

\paragraph*{\textbf{Combined strong connectivity.}}
The family $\GSC$ consists of graphs in $\GU$ in which every state can reach every other along directed paths, ignoring input and output labels.
With positive weights on all allowed transitions and $q_x>0$ for every input, the state chain is irreducible and has a unique stationary distribution $\pi$ with $\pi(s)>0$ for every state.
The device and input distribution thus fix the stationary laws $P_Y$ and $P_Z$ without any further choice of preparation.

Without strong connectivity, some states may be transient, or the stationary distribution may not be unique.
In Fig.~\ref{fig:minimality}(c), A is absorbing and T is transient, so $\pi(\mathrm{A})=1$ and $\pi(\mathrm{T})=0$.
In Fig.~\ref{fig:minimality}(d), one absorbing state always emits 0 and the other always emits 1, so the stationary output law depends on the initial state distribution.

In Fig.~\ref{fig:minimality}(e,f), input 0 always leads to one state and input 1 to the other, so strong connectivity requires both inputs.

\paragraph*{\textbf{Predictive minimality.}}
\leavevmode\label{sec:weighted-minimality}\label{sec:internal-predictive}\ignorespaces
For fixed weights $\boldsymbol p$, two internal states $s$ and $r$ are predictively equivalent if and only if
\begin{equation}
P_{\boldsymbol p}(\mathbf y\mid s,\mathbf x)=P_{\boldsymbol p}(\mathbf y\mid r,\mathbf x)
\label{eq:predictive}
\end{equation}
for all finite input and output words $\mathbf x$ and $\mathbf y$ of equal length.
A weighted model is predictively minimal if each state has a distinct response law.
Internal states need not coincide with causal states (Appendix~\ref{app:history-models}).

In the coin model $g_{4100}$ in Fig.~\ref{fig:minimality}(b), input $x\in\{0,1\}$ flips the state with probability $r_x$ and leaves it unchanged with probability $1-r_x$.
The output equals the label of the resulting state \cite{thompson2017}, so the probability of emitting 1 is $r_x$ from state 0 and $1-r_x$ from state 1.
At uniform weights ($r_0=r_1=1/2$), the outputs are IID and uniform for every prescribed input sequence, regardless of the initial state.
A one-state model emitting uniform IID outputs therefore reproduces the same response law, illustrating how distinct models can generate the same observation laws \cite{riecherselliott2025}.
For $0<r_0,r_1<1$, the graph remains unchanged and both states allow every finite input-output sequence.
Yet their response laws differ if $r_x\ne1/2$ for at least one input.
We therefore study the full family $\GSC$, without requiring predictive minimality at uniform weights.

\paragraph*{\textbf{Uniform-weight predictive minimality.}}
\leavevmode\label{sec:uniform-weight-comparison}\ignorespaces
For an input-enabled graph, conditional uniform weights $\boldsymbol p_{\mathrm u}$ assign equal probabilities to all allowed outputs for each state-input pair:
\begin{equation}
p_{\mathrm u}(y\mid s,x)=
\begin{cases}1/d(s,x),&\delta(s,x,y)\ne\bot,\\0,&\text{otherwise}.\end{cases}
\label{eq:uniform}
\end{equation}
For $a=1$, Eq.~\eqref{eq:uniform} reduces to the uniform weighting used for autonomous models \cite{johnson2024,feldman2008}.
We take $\boldsymbol p=\boldsymbol p_{\mathrm u}$ as a common reference setting for our study of $\GSC$.
The graphs in $\GSC$ that are predictively minimal under $\boldsymbol p_{\mathrm u}$ form $\GTM$.
At these weights, predictive minimality can be tested directly from the transition structure, as in the autonomous case \cite{johnson2024}.
Two states are predictively equivalent if and only if they have the same set of allowed finite input-output sequences (Appendix~\ref{app:uniform-predictive-equivalence}).

Strong connectivity does not imply predictive minimality.
The two graphs in Fig.~\ref{fig:minimality}(e,f) have the same state updates.
In (e), both states always emit 1.
In (f), one state always emits 1 and the other always emits 0.
Only the graph in (f) has distinct response laws for the two states and hence belongs to $\GTM$.
The three graph families are nested as $\GU\supseteq\GSC\supseteq\GTM$.
We use $\GTM$ to check how requiring predictive minimality at uniform weights affects the results.

\paragraph*{\textbf{Complete transition tables.}}
\leavevmode\label{sec:target}\ignorespaces
In a complete transition table, every state-input pair allows all $b$ outputs, so $m=nab$.
Let $\GCSC\subseteq\GSC$ denote the family of strongly connected graphs with complete transition tables.

Under conditional uniform weights, $p_{\mathrm u}(y\mid s,x)=1/b$ for every state, input and output.
Given any initial state and any prescribed input word of length $L$, each output word of the same length has probability $b^{-L}$ (Appendix~\ref{app:uniform-predictive-equivalence}).
All states are therefore predictively equivalent, so $\GCSC\cap\GTM=\varnothing$ for $n>1$.
At these weights, all graphs in $\GCSC$ generate the same $P_Y$, regardless of their state updates or the input distribution.
For a fixed input distribution $\boldsymbol q$, they also generate the same $P_Z$.
Both records are IID, so $\EY=\EZ=0$.

\paragraph*{\textbf{Graph enumeration.}}
\leavevmode\label{sec:canonical-generation}\label{sec:ccp}\label{sec:results}\label{sec:enumeration-results}\ignorespaces
We exhaustively enumerate each graph family, retaining one representative per state-isomorphism class (Appendix~\ref{app:ccp}).
For fixed $(n,a,b)$, the integer ID $k$ of $g_k$ uniquely identifies its state-isomorphism class and encodes its canonical transition table (Appendix~\ref{app:ccp-encoding}).
Decoding $k$ recovers the table and hence the graph (Appendix~\ref{app:ccp-decoding}).

For $(n,a,b)=(2,2,2)$, the families $\GU$, $\GSC$, $\GTM$, and $\GCSC$ contain $2{,}080$, $1{,}540$, $1{,}284$, and $120$ graphs, respectively.

\paragraph*{\textbf{Numerical methods and process comparison.}}
We compute predictive information numerically from the block entropies of the output and joint records.
To test whether two devices have identical output statistics at every length, we compare a finite set of sequence probabilities using exact arithmetic (Appendix~\ref{app:memory-methods}).

\section{Predictive information across transition structures}
\label{sec:memory}
To compare different transition structures $\delta$, we study stationary records under conditional uniform weights $\boldsymbol p_{\mathrm u}$ and uniform inputs $\boldsymbol q_{\mathrm u}$.
We begin with the examination of all $1{,}540$ binary two-state graphs in $\GSC$ (see the selected graph structures in Fig.~\ref{fig:gallery-io}).
This allows us to analyze how often recording the inputs adds predictive information and by how much.
We then test whether the complete output law determines this gain.

\subsection{Output predictive information and input-record gain}
\label{sec:memory-catalogue}

\begin{figure}[t]
\centering
\includegraphics[width=\columnwidth]{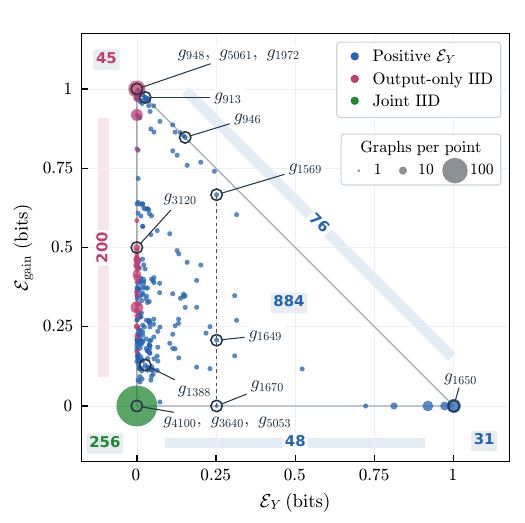}
\caption{
Output predictive information $\EY$ and input-record gain $\Egain$.
The plot includes all 1,540 graphs in $\GSC$ with $(n,a,b)=(2,2,2)$ at $\boldsymbol p=\boldsymbol p_{\mathrm u}$ and $\boldsymbol q=\boldsymbol q_{\mathrm u}$.
All plotted quantities are calculated numerically and resolved to at least six decimal places (Appendix~\ref{app:memory-methods}).
Each filled marker represents graphs with coincident coordinates at this resolution, with area proportional to their number.
The bold numbers indicate the numbers of graphs at the three vertices, along the three edges (excluding their endpoints), and in the interior of the triangle.
Hollow circles mark selected graphs, with IDs grouped when their coordinates coincide.
The dashed vertical line connects three graphs with the same output law and different input-record gains (Sec.~\ref{sec:memory-equivalence}).
}
\label{fig:memory-catalogue}
\end{figure}

Recording the inputs gives a positive input-record gain $\Egain>0$ in 78\% (1,205 of 1,540) of the graphs in $\GSC$.
The mean gain across all 1,540 graphs is $0.348$~bit.
Even when the outputs are IID, or $\EY=0$, recording the inputs still adds predictive information in 49\% of these graphs, compared with 92\% for non-IID outputs.

Figure~\ref{fig:memory-catalogue} illustrates the distribution of $\EY$ and $\Egain$ across the catalogue, with one representative per state-isomorphism class.
Grouping the graphs by $(\EY,\Egain,H(\pi))$ splits only the group at the origin, leaving all 275 graph groups with $\EZ>0$ unchanged (Appendix~\ref{app:state-entropy-gaps}).
The plotted coordinates satisfy $\EY\geq0$, $\Egain\geq0$, and $\EZ=\EY+\Egain\leq1$ bit.
Graphs with IID outputs and $\Egain>0$ lie on the vertical axis above the origin.
The lower edge corresponds to $\Egain=0$ and the sloping boundary to $\EZ=1$~bit.
Along that boundary, $\Egain$ is either zero or between about $0.847$ and $1$~bit.
The graphs $g_{946}$ and $g_{948}$ lie at the ends of this positive range and differ only in the output label on one transition.

Recording the inputs can leave predictive information unchanged even when the input and output records are statistically dependent and $\EZ>0$.
We find 72 such graphs.
In each of these graphs, the past outputs and the future outputs each determine the state at the past-future boundary (Appendix~\ref{app:zero-gain}).
Since the past and future are independent given this state, the outputs already capture all the information shared between the two halves.

\subsection{Input-record gain at fixed output law}
\label{sec:memory-equivalence}
How many distinct output and joint laws do the 1,540 graphs generate?
For binary two-state devices with specified stationary preparations, comparing word probabilities of length three suffices to determine whether their complete observation laws are identical \cite{tzeng1992,kiefer2020} (Appendix~\ref{app:memory-tests}).
For $V=Y$ or $Z$,
\begin{equation}
P_V=P_V'
\Leftrightarrow
P_V(\mathbf v)=P_V'(\mathbf v)
\quad \forall\,\mathbf v:\ |\mathbf v|=3.
\label{eq:finite-law-equivalence}
\end{equation}
This criterion tests model probabilities, whereas approaching the full predictive information can require much longer records.
Using the $2\times2$ input-averaged output matrices $B_y$, we compute the eight probabilities $P_Y(y_1y_2y_3)=\pi B_{y_1}B_{y_2}B_{y_3}\mathbf{1}$ in exact arithmetic, and similarly for $P_Z$ (Appendix~\ref{app:observation-matrices}).
Up to global exchanges of input and output labels, we find 108 distinct output laws $P_Y$ and 342 distinct joint laws $P_Z$.
Among the 108 output-law classes, 89 contain devices with different input-record gains, including 87 of the 105 non-IID classes (Appendix~\ref{app:gain-prevalence}).

For IID outputs ($\EY=0$), $\Egain$ can differ by one bit between devices with identical $P_Y$.
The devices $g_{4100}$, $g_{3120}$, and $g_{948}$ (the two-variable XOR process of Ref.~\cite{james2016}) all generate uniform IID outputs and have the same state entropy $H(\pi)=1$~bit.
Recording the inputs adds $0$, $1/2$, and $1$~bit, respectively.

For non-IID outputs ($\EY>0$), we find a difference of $2/3$~bit in $\Egain$ among three devices with identical $P_Y$.
The circles on the dashed vertical line in Fig.~\ref{fig:memory-catalogue} represent $g_{1670}$, $g_{1649}$, and $g_{1569}$ from bottom to top.
Their outputs follow the same first-order Markov chain with
\begin{equation}
P(Y_t=0\mid Y_{t-1}=0)=0,\quad
P(Y_t=0\mid Y_{t-1}=1)=\tfrac12.
\label{eq:matched-output-law}
\end{equation}
Hence $\EY=I(Y_{-1}:Y_0)=h_2(1/3)-2/3\simeq0.2516$~bit, where $h_2$ denotes the binary entropy function.
All three have $H(\pi)=h_2(1/3)\simeq0.9183$~bit.
In the binary two-state catalogue, only this non-IID output law and its output complement admit both $\Egain=0$ and $\Egain>0$ (Appendix~\ref{app:zero-positive}).

The input-record gains of these three devices are $0$, approximately $0.2075$, and $2/3$~bit, respectively.
When $Y_{t-1}=1$, $g_{1670}$ (All-Is-Golden) \cite{barnett2015} generates $Y_t$ independently of the inputs, $g_{1649}$ (output-complemented Feedback NOR) \cite{barnett2015} gives $Y_t=X_t$, and $g_{1569}$ gives $Y_t=X_{t-1}$.
The past outputs already determine $S_0=Y_{-1}$ in $g_{1649}$, while the future outputs determine $S_0=1-Y_0$ in $g_{1569}$.
Recording the future inputs alone suffices to obtain the full gain in $g_{1649}$, and recording the past inputs alone suffices in $g_{1569}$.

An experimenter who controls the inputs may know the current input-output pair while choosing to record only the outputs.
We ask whether the additional knowledge of the single-step joint distribution $P(X_t,Y_t)$ on top of the complete output law $P_Y$ allows us to determine $\Egain$.
The device $g_{1670}$ ignores its inputs, while $Y_t$ in $g_{1569}$ depends only on earlier inputs.
With IID inputs, $P(X_t,Y_t)=P(X_t)P(Y_t)$ in both devices.
The two devices have identical $P_Y$ and $P(X_t,Y_t)$, with $\Egain=0$ for $g_{1670}$ and $2/3$~bit for $g_{1569}$.

To examine how much knowledge of $P(X_t,Y_t)$ constrains the gain, we compare the differences in $\Egain$ between graphs with the same $P_Y$, and between graphs that also share $P(X_t,Y_t)$.
We count individual graphs with the input and output labels held fixed (Table~\ref{tab:bias-boundaries}).
For at least 1,427 of the 1,540 binary two-state graphs, we find another graph with the same $P_Y$ and a different $\Egain$.
For at least 943 graphs, we find another graph with the same $P_Y$ and $P(X_t,Y_t)$ but a different $\Egain$.

For non-IID outputs, both catalogues contain cases where knowing $P(X_t,Y_t)$ does not narrow the range of $\Egain$.
In both catalogues, however, $P(X_t,Y_t)$ differs between the two devices in every pair with the largest difference in $\Egain$.
The maximum falls only slightly, from about $0.885$ to $0.844$~bit in the binary two-state catalogue and from about $1.485$ to $1.417$~bits in the three-state $(3,2,2)$ catalogue (Appendix~\ref{app:gain-prevalence}).

The graphs $g_{913}$ and $g_{1388}$ attain the two-state maximum difference of about $0.844$~bit at fixed $P_Y$ and $P(X_t,Y_t)$.
Exchanging the input labels at state $0$ of $g_{913}$ gives $g_{1388}$ after state relabeling.
With uniform inputs, the exchange leaves the input-averaged output matrices unchanged, preserving $P_Y$ and $H(\pi)$.
Both inputs produce output $1$ at the affected state, so $P(X_t,Y_t)$ is also unchanged.
In $g_{913}$, each input specifies whether the state switches, while in $g_{1388}$, each input sets the next state $S_{t+1}=X_t$ independently of the current state.
We obtain $\EZ=1$~bit for $g_{913}$ and $\EZ\simeq0.156$~bit for $g_{1388}$.

\section{Sensitivity to weights}
\label{sec:memory-controls}
\label{sec:memory-topologies}

\begin{figure*}[t]
\centering
\includegraphics[width=\textwidth]{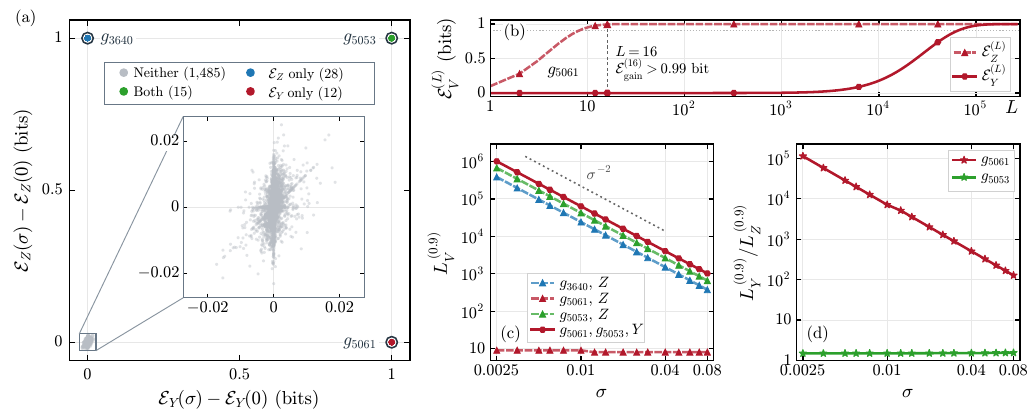}
\caption{Predictive information under weak perturbations at fixed topology and $\boldsymbol q=\boldsymbol q_{\mathrm u}$.
(a) Changes in $\EY$ and $\EZ$ at $\sigma=0.01$.
The inset enlarges the boxed region, and the legend counts graphs.
``Neither'' denotes graphs for which neither record met the half-bit increase criterion in the sampled perturbations.
The circles mark the three graphs studied in panels (b)-(d).
(b) $\EZL$ and $\EYL$ for one perturbation of $g_{5061}$ from (a) at $\sigma=0.01$.
The vertical guide marks $L=16$ in Eq.~\eqref{eq:finite-input-gap}, and the horizontal guide marks $0.9$ bit.
(c) The first half-window length $L_V^{(0.9)}$ at which record $V$ reaches $0.9$ bit.
The dotted line is a $\sigma^{-2}$ guide.
(d) The ratio $L_Y^{(0.9)}/L_Z^{(0.9)}$ for the two graphs where both records reach that level.
The perturbation directions are fixed throughout (b)-(d), with matched directions for $g_{5061}$ and $g_{5053}$ (Appendix~\ref{app:finite-weight-scaling}).
}
\label{fig:weak-weight-response}
\end{figure*}

We now keep the transition graph $\delta$ and uniform input distribution $\boldsymbol q_{\mathrm u}$ fixed and vary the weights $\boldsymbol p$ around $\boldsymbol p_{\mathrm u}$.
We ask how much an arbitrarily weak change can increase the predictive information in each record and how long an observer must watch to detect the increase.

\subsection{Discontinuities in predictive information}
In the binary two-state catalogue, an arbitrarily weak perturbation $\sigma$ can make the input-record gain $\Egain$ jump from zero to one bit or from one bit to zero.
With the set of allowed transitions fixed, any jump in $\EY$ or $\EZ$ away from uniform weights is upward (Appendix~\ref{app:jump-direction}).
These jumps occur only in the infinite-record limit, since both $\EYL$ and $\EZL$ vary continuously with the weights at any fixed window length $L$.

To examine how common such jumps are, we survey all $1{,}540$ graphs in $\GSC$.
For each state-input pair $(s,x)$ that allows both outputs, we draw an independent standard Gaussian variable $\xi_{s,x}$ and set
\begin{equation}
p_\sigma(1\mid s,x)=\tfrac12+\sigma\xi_{s,x},\qquad(\sigma\geq0).
\label{eq:weak-weight-path}
\end{equation}
with the complimentary output probability $p_\sigma(0\mid s,x)=1-p_\sigma(1\mid s,x)$.
Here, we test three independent directions per graph, each at three perturbation amplitudes $\sigma=0.01,0.005,0.002$.
All sampled perturbations satisfy $\sigma|\xi_{s,x}|\ll 1/2$, so every allowed weight stays positive.
Absent transitions and deterministic rows remain unchanged.
Each device starts in its stationary distribution $\pi_\sigma$ and Eq. (\ref{eq:weak-weight-path}) remain unchanged over steps.

We identify the same 55 graphs at all three amplitudes and in every draw by requiring the numerical lower bound on the increase in either $\EY$ or $\EZ$ to exceed half a bit [Fig.~\ref{fig:weak-weight-response}(a)].
We show analytically that all 55 graphs exhibit a discontinuity in predictive information (Appendix~\ref{app:weak-weight-survey}).
For each record $V$ with a confirmed jump in $\mathcal E_V$, $\mathcal E_V=0$ at uniform weights and $\mathcal E_V\to1$~bit as $\sigma\to0^+$ along a generic fixed direction.
In this limit, $\Egain$ increases in the 28 graphs where only $\EZ$ jumps, stays zero in the 15 where both jump, and decreases in the 12 where only $\EY$ jumps (Table~\ref{tab:weak-weight-responses}).

Restricting the analysis to $\GTM$ would miss all 43 confirmed jumps in $\EZ$.
These jumps occur among the 256 graphs in $\GSC\setminus\GTM$, which have IID joint records at uniform weights and inputs (Appendix~\ref{app:weak-weight-survey}).

\begin{table}[t]
\caption{Jumps in the 55 graphs with $\boldsymbol q=\boldsymbol q_{\mathrm u}$.
In $a\to b$, $a$ is the uniform-weight value ($\sigma=0$) and $b$ is the limit as $\sigma\to0^+$ along a generic fixed direction.
Lengths are per side for a $0.9$-bit target at small $\sigma>0$.}
\label{tab:weak-weight-responses}
\centering\small
\renewcommand{\hline}{\noalign{\vskip2.5pt{\color{black!25}\hrule height0.25pt}\vskip2.5pt}}
\setlength{\tabcolsep}{3pt}
\begin{tabular*}{\columnwidth}{@{\extracolsep{\fill}}lccc@{}}
\toprule
Graph group & Only $\EZ$ jumps & Both jump & Only $\EY$ jumps\\
\midrule
Total graphs & 28 & 15 & 12\\
Graphs in $\GTM$ & 0 & 0 & 12\\
\hline
$\EY$ & $0\to0$ & $0\to1$ & $0\to1$\\
$\EZ$ & $0\to1$ & $0\to1$ & $1\to1$\\
$\Egain$ & $0\to1$ & $0\to0$ & $1\to0$\\
\hline
$L_Y^{(0.9)}$ & Unattainable & $\Theta(\sigma^{-2})$ & $\Theta(\sigma^{-2})$\\
$L_Z^{(0.9)}$ & $\Theta(\sigma^{-2})$ & $\Theta(\sigma^{-2})$ & $\Theta(1)$\\
\bottomrule
\end{tabular*}
\end{table}

Even knowing the complete joint law $P_Z$ at uniform weights does not determine whether predictive information will jump.
All 120 graphs with complete transition tables ($\GCSC$) generate the same uniform IID joint law at these weights under uniform inputs (Sec.~\ref{sec:families}).
Along generic perturbation directions, 12 of these complete-table graphs have a confirmed jump in $\EZ$ alone, and three have jumps in both $\EY$ and $\EZ$.

The output statistics of two devices can change in exactly the same way under perturbation, while $\EZ$ jumps in only one of them.
At uniform weights, $g_{5053}$ and $g_{5061}$ both give IID outputs with $P(Y_t=1)=1/4$.
The two graphs differ only by an exchange of the input labels at state $1$, and we match the perturbations by exchanging the corresponding weights as well.
With uniform inputs, this exchange leaves the input-averaged output matrices $B_y$ unchanged, therefore preserving $P_Y$ at every amplitude $\sigma$ (Appendix~\ref{app:finite-weight-scaling}).
For generic matched perturbations, $\EY$ jumps from zero to one bit in both devices.
For $g_{5053}\in\GSC\setminus\GTM$, $\EZ$ also make the same jump, and $\Egain$ remains zero.
In constrast, $\EZ$ for $g_{5061}\in\GTM$ is already one bit at $\boldsymbol p_{\mathrm u}$ and remains unchanged under perturbation, so $\Egain$ falls from one bit to zero.

\subsection{Observation length and input-record gain}
\label{sec:weak-weight-length}
Recording the inputs can shorten the observation length by several orders of magnitude for a given target level of predictive information.
For the perturbation $\sigma=0.01$ of $g_{5061}$, in which only $\EY$ jumps as shown in Fig.~\ref{fig:weak-weight-response}(b), the joint record reaches $0.9$~bit with $L=9$.
The output record needs $L=63{,}699$ to reach the same target, about $7{,}000$ times longer (Appendix~\ref{app:finite-weight-scaling}).
With just 16 observations per side, recording the inputs adds nearly one bit of predictive information,
\begin{equation}
\EgainL[16]\simeq0.994\text{ bit},
\label{eq:finite-input-gap}
\end{equation}
even though the infinite-record gain $\Egain$ is zero.
As $\sigma\to0^+$, $L_Y^{(0.9)}$ grows as $\sigma^{-2}$ while $L_Z^{(0.9)}$ stays at nine, so their ratio diverges [Fig.~\ref{fig:weak-weight-response}(c,d)].

So why does the required observation length diverge inverse square for outputs alone?
Recording the inputs eliminates the need to detect a small difference in output probabilities.
In this case, we can track how often output 1 occurs on even and odd steps separately for each input.
In $g_{5061}$, consider the inputs that accompany output 1 (see structure in Fig.~\ref{fig:gallery-io}).
There are two possible patterns.
In one pattern, the observation $Y_t=1$ occurs only with input 0 on even time steps and only with input 1 on odd steps.
In the other pattern, the roles of the inputs are reversed.
A single occurrence of output 1 identifies the pattern if we also record the inputs.
From observing outputs alone, we must determine whether output 1 is more likely on even or odd steps, as in the alternating biased coins process \cite{travers2025}.
Within either pattern, let $p_{\mathrm{even}}$ and $p_{\mathrm{odd}}$ denote the probabilities of output 1 on even and odd steps.
At uniform weights, both patterns give IID outputs with $p_{\mathrm{even}}=p_{\mathrm{odd}}=1/4$.
A weak perturbation $\sigma$ breaks this balance and makes output 1 slightly more likely on even steps in one pattern and on odd steps in the other.
Therefore, we can distinguish the patterns given enough observations (Appendix~\ref{app:weak-weight-survey}).

How many observations do we need to tell which probability is higher?
Let $\epsilon=|p_{\mathrm{even}}-p_{\mathrm{odd}}| \propto \sigma$.
In a window of length $L$, fluctuations in the observed proportions of ones on even and odd steps are of order $L^{-1/2}$.
To distinguish the two patterns, these fluctuations must be small compared with $\epsilon$.
We thus expect $L_Y^{(0.9)}$ to grow as $\epsilon^{-2}$.

On the other hand, we do not need to distinguish the two probabilities if the inputs are recorded.
A single occurrence of output 1 is sufficient to identify the pattern.
The average waiting time for output 1 remains short because $p_{\mathrm{even}}$ and $p_{\mathrm{odd}}$ both approach $1/4$ even as their difference vanishes.

Recording the inputs can also make a small probability difference easier to detect.
In $g_{5053}$, both $\EY$ and $\EZ$ jump.
Under matched perturbations, the even--odd difference in output probabilities is the same $\epsilon$ as in $g_{5061}$.
We again track how often output 1 occurs on even and odd steps separately for each input.
In both patterns, output 1 occurs only with input 1 (see Fig.~\ref{fig:gallery-io}).
A single occurrence therefore no longer identifies the pattern.
By considering only steps with $X_t=1$, retain every occurrence of output 1 but only half the observations on average.
This doubles the even-odd probability difference to $2\epsilon$, but $L_Z^{(0.9)}$ still diverges as $\epsilon\to0$.
At $\sigma=0.01$, the two devices have identical $P_Y$ and $\Egain=0$ under the matched perturbation.
The observation length ratio $L_Y^{(0.9)}/L_Z^{(0.9)}$ is about $1.5$ in $g_{5053}$ and $7{,}000$ in $g_{5061}$.
At $L=16$, the finite-window gain is nearly zero in $g_{5053}$ but nearly one bit in $g_{5061}$ (Appendix~\ref{app:finite-weight-scaling}).

Recording the inputs can tell us when the internal state changes, even though we cannot observe the state itself.
In $g_{3640}$ where only $\EZ$ jumps, the state switches whenever the input is 1 and remains unchanged otherwise (see Fig.~\ref{fig:gallery-io}).
Therefore, if we consider only the steps with input 1, the two states alternate.
We can then group these observations by state without knowing which state is which.
At uniform weights, output 1 has probability $1/2$ in both groups.
A weak perturbation makes it slightly more likely in one group than in the other.
From outputs alone, we cannot tell when the state switches and therefore cannot group the observations in this way.
In $g_{3640}$ and the other graphs where only $\EZ$ jumps, $\EY\to0$ as $\sigma\to0^+$.
Only the joint record can reach $0.9$~bit for sufficiently small $\sigma>0$ (Appendix~\ref{app:weak-weight-survey}).

A weak perturbation can change the infinite-record gain by one bit while leaving the finite-window gain almost unchanged.
Even a long observation window can be too short to detect the small probability difference.
For $1\ll L\ll\sigma^{-2}$, we have $\EgainL(\sigma)\simeq\Egain(0)$ (Table~\ref{tab:weak-weight-responses} and Appendix~\ref{app:intermediate-gain}).
In $g_{3640}$, $\EgainL(\sigma)$ is nearly zero in this range even though $\Egain(\sigma)$ is nearly one bit.
In contrast, $\EgainL(\sigma)$ for $g_{5061}$ is nearly one bit even though $\Egain(\sigma)=0$ [Eq.~\eqref{eq:finite-input-gap}].
As the perturbation weakens, this range of observation lengths widens.
In Sec.~\ref{sec:bias-time}, we return to $g_{5061}$ and find the same contrast between finite-window and infinite-record gains when we vary the input probability at fixed weights [Fig.~\ref{fig:bias-time}(a,b)].

\section{Effects of input distribution}
\label{sec:input-driving}
\label{sec:memory-inputs}
By varying the input distribution, how much can we change the value of recording the inputs?
Here, we consider both the input-record gain and the time saved in reaching a given level of predictive information.
The device are fixed at conditional uniform weights $\boldsymbol p_{\mathrm u}$ and vary the input probability $q_1=P(X_t=1)$.

\begin{figure}[t]
\centering
\includegraphics[width=\columnwidth]{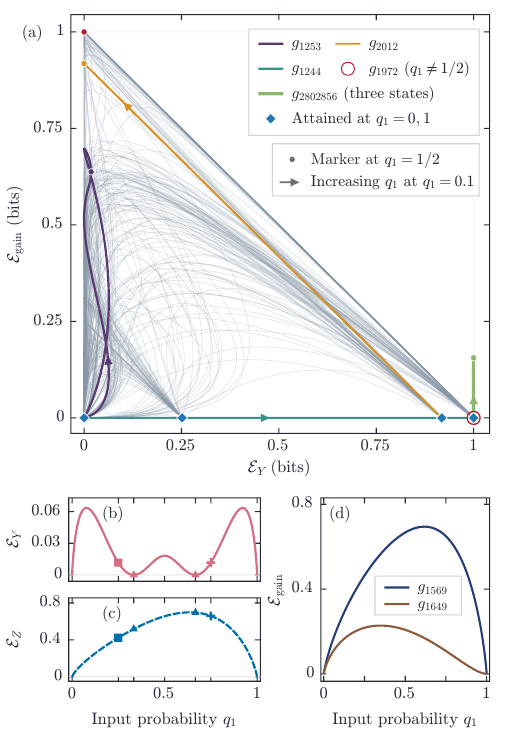}
\caption{Predictive information as the input probability $q_1$ varies at conditional uniform weights.
(a) Gray paths represent two-state devices.
The green three-state path shows varying gain at a fixed complete output law.
The red point is shared by $g_{1972}$ and $g_{1244}$.
(b,c) $\EY$ and $\EZ$ for $g_{1253}$.
The triangles mark two biases with the same IID output law, and the square and plus sign mark two biases with the same non-IID output law.
(d) Gain curves for two devices with the same output law at each $q_1$.}
\label{fig:memory-inputs}
\end{figure}

\subsection{Input-record gain in a fixed device}
\label{sec:bias-gain}
Changing the input distribution can raise the input-record gain from zero to one bit in the same two-state device.
Each path indicated by the gray curves in Fig.~\ref{fig:memory-inputs}(a) shows how $\EY$ and $\Egain$ vary with $q_1$ for a fixed device.
The four blue diamond points correspond to constant inputs with $\Egain=0$.
At $q_1=0,1$, we use the limiting stationary distribution from the interior.

The entire increase in gain $\Egain$ can come from a loss of output predictive information $\EY$.
In $g_{1972}$, for example, outputs 0 and 1 are equally likely for every $q_1$.
However, $\EY$ suddenly drops from one bit to zero at $q_1=1/2$, while $\EZ$ remains at one bit.
To see why, consider the two states structure in Fig.~\ref{fig:gallery-io}.
The device switches states at every step, regardless of the input.
In state 0, the output differs from the input, whereas in state 1, they agree \cite{barnett2015}.
Since the device spends half its time in each state, both outputs are equally likely even when one input is much more likely than the other.
With the inputs recorded, a single input-output pair can identify the current state.
The joint past and the joint future therefore each tell us whether state 1 occurs on even or odd steps.
They share this one bit of predictive information even for a single observation on each side, giving $\EZL=1$~bit for every $L$ and every $q_1$.

From outputs alone, we can still tell these two patterns apart when $q_1\ne1/2$.
The probability of output 1 is $1-q_1$ in state 0 and $q_1$ in state 1.
We can therefore distinguish the two states by comparing how often output 1 occurs on even and odd steps.
In the infinite-record limit, the past and future again share one bit, giving $\EY=1$~bit.
At $q_1=1/2$, however, output 1 has probability $1/2$ in both states.
The outputs become IID and uniform, so $\EY=0$ and the $\Egain$ jumps from zero to one bit.
The same loss of output predictive information can also occur continuously.
In $g_{2012}$, $\EY$ decreases continuously to zero as $q_1$ approaches $1/2$, while $\EZ=0.918$~bit is constant for all $q1$ [orange path in Fig.~\ref{fig:memory-inputs}(a)].

The gain $\Egain$ can also increase because the joint record carries more predictive information.
Consider $g_{1253}$ in Fig.~\ref{fig:memory-inputs}(b,c).
The curve for $\EY$ is symmetric about $q_1=1/2$, whereas that for $\EZ$ is not.
At $q_1=1/3$, $\EY=0$ with $P(Y_t=1)=2/3$.
Exchanging the input probabilities ($q_1=2/3$) gives exactly the same IID output law (Appendix~\ref{app:input-reflection}).
In both cases, $\Egain=\EZ$, but the gain increases from approximately $0.517$ to $0.696$~bit.

The square and plus sign in Fig.~\ref{fig:memory-inputs}(b,c) correspond to the same non-IID output law but different gains.
In fact, the symmetry of $\EY$ in Fig.~\ref{fig:memory-inputs}(b) extends to the probability of every output sequence.
Exchanging the input probabilities therefore preserves the complete output law,
\begin{equation}
    P_Y^{(q_1)}=P_Y^{(1-q_1)},\qquad 0<q_1<1.
    \label{eq:reflected-driving-law}
\end{equation}
In our binary two-state catalogue, 182 graphs satisfy Eq.~\eqref{eq:reflected-driving-law}.
For 24 of them, exchanging the input probabilities can change the gain (Appendix~\ref{app:input-reflection}).

The output law can, however, change as we vary $q_1$ between the two settings.
In $g_{1253}$, for example, the outputs are IID at $q_1=1/3$ and $2/3$ but non-IID at $q_1=1/2$ [Fig.~\ref{fig:memory-inputs}(b)].
Suppose now that the output law remains unchanged throughout the entire range of input probabilities, $P_Y^{(q_1)}=P_Y^{(1/2)}$ for all $0<q_1<1$.
Can we still vary the $\Egain$ by changing $q_1$?

This is impossible for any two-state device in our catalogue at $\boldsymbol p=\boldsymbol p_{\mathrm u}$.
In fact, the gain is zero for all 139 graphs satisfying this stronger condition.
For each of these graphs, $\EYL=\EZL$ for every $L$ (Appendix~\ref{app:three-state-driving}).
Recording the inputs therefore saves no observation time.

With three states, we can vary the gain while keeping the complete output law unchanged.
For non-IID outputs, our entire three-state catalogue contains only one such transition structure up to input and output relabeling (Appendix~\ref{app:three-state-driving}).
The green path in Fig.~\ref{fig:memory-inputs}(a) shows how the gain varies with $q_1$ in $g_{2802856}$ (Fig.~\ref{fig:gallery-322}) while $\EY$ remains at one bit.

\subsection{Inferring the value of recording the inputs}
\label{sec:bias-inference}
In Sec.~\ref{sec:memory-equivalence}, we found that two devices can have the same output law at uniform inputs $\boldsymbol{q}_{\mathrm u}$ but different input-record gains.
An experimenter can, however, vary the input distribution $\boldsymbol{q}$ of the same device and observe how the output statistics change.
Can we then infer $\Egain(\boldsymbol{q}_{\mathrm u})$ from the outputs alone?

We consider a black box that belongs to our binary two-state catalogue.
Here, we assume conditional uniform weights $\boldsymbol p=\boldsymbol p_{\mathrm u}$, but we do not know which transition graph describes black box.
Suppose we know the exact output law of the black box for every $0<q_1<1$.
We can then rule out any graph that gives a different output law at even one value of $q_1$.
We can infer $\Egain(1/2)$ if all the remaining graphs give the same value.

Consider $g_{1649}$ and $g_{1569}$ from Sec.~\ref{sec:memory-equivalence}.
The output law changes with $q_1$, but it is the same for both devices at each $0<q_1<1$ (Appendix~\ref{app:bias-tests}).
That is, from outputs alone, we cannot tell the two devices apart.
Yet their gains at uniform inputs differ [Fig.~\ref{fig:memory-inputs}(d)].
To distinguish them, we need only check which input accompanies output 0.
At uniform inputs, the accompanying input is always 0 in $g_{1649}$ and equally likely to be 0 or 1 in $g_{1569}$.

Suppose an experimentalist sees the current input on a monitor but records only the outputs.
By counting the occurrences of each input-output pair, the experimentalist can still estimate the single-step distribution $P(X_t,Y_t)$.
We now combine $P_Y$ for all $0<q_1<1$ with $P(X_t,Y_t)$ at $q_1=1/2$.
Together, these statistics uniquely determine $\Egain(1/2)$ for every device in our binary two-state catalogue (Table~\ref{tab:bias-boundaries}).
Among all 1,540 graphs in $\GSC$, at uniform inputs, 1,427 graphs have a counterpart with the same output law but a different gain.
Requiring the output laws to agree at every $0<q_1<1$ reduces this number to 286.
If we also require $P(X_t,Y_t)$ to agree at $q_1=1/2$, the number falls to zero.
Even when several graphs satisfy both matching conditions, they give the same $L_Y^{(e)}$ and the same $L_Z^{(e)}$ at uniform inputs for any target $e$ (Appendix~\ref{app:gain-prevalence-sweep}).

\begin{table}[t]
\caption{Inferring the input-record gain at uniform inputs.
Of the 1,540 binary two-state graphs, we count those for which another graph matches the specified statistics but differs in gain at $q_1=1/2$.
Input and output labels are fixed (Appendices~\ref{app:gain-prevalence} and~\ref{app:gain-prevalence-sweep}).}
\label{tab:bias-boundaries}
\centering\small
\setlength{\tabcolsep}{3pt}
\begin{tabular*}{\columnwidth}{@{\extracolsep{\fill}}lcc@{}}
\toprule
\shortstack[l]{Input probabilities\\for matching $P_Y$} & $P_Y$ alone & Also $P(X_t,Y_t)$ at $q_1=1/2$\\
\midrule
$q_1=1/2$ & 1,427 & 943\\
All $0<q_1<1$ & 286 & 0\\
\bottomrule
\end{tabular*}
\end{table}

\subsection{Observation time saved by recording the inputs}
\label{sec:bias-time}

\begin{figure}[t]
\centering
\includegraphics[width=\columnwidth]{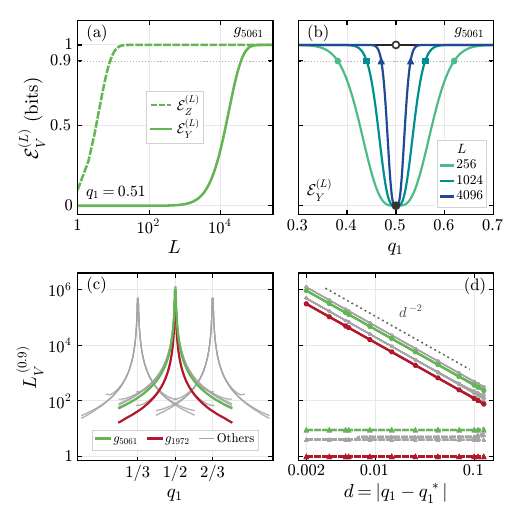}
\caption{Observation lengths and predictive information near input cancellation.
(a) Both records approach one bit on very different time scales.
(b) Only the infinite-record predictive information $\EY$ (black) is discontinuous.
The open circle marks the limit from either side and the filled circle the value at cancellation.
(c) Observation lengths for outputs alone in all 27 graphs.
(d) Near cancellation, the required length diverges for outputs alone (solid) but stays bounded for the joint record (dashed).
Panels (c,d) share a legend.}
\label{fig:bias-time}
\end{figure}

In Sec.~\ref{sec:weak-weight-length}, we found that recording the inputs can shorten the observation time by several orders of magnitude.
In $g_{5061}$, we varied the response probabilities $\boldsymbol p$ at uniform inputs $\boldsymbol q=\boldsymbol q_{\mathrm u}$.
Here, we keep the weights uniform $\boldsymbol p=\boldsymbol p_{\mathrm u}$ and find that recording the inputs gives a similar reduction in observation time even when $\boldsymbol q$ deviates only slightly from uniformity.
For example, at $q_1=0.51$, both records ultimately carry one bit of predictive information.
Yet to reach $0.9$~bit, the output observer needs 36,938 observations per side, compared with only 9 for the joint observer, as shown in Fig.~\ref{fig:bias-time}(a).

When $q_1$ is small, we may have to wait a long time for input 1 to occur (Appendix~\ref{app:input-endpoints}).
In $g_{5061}$, however, $L_Y^{(0.9)}$ grows without bound as the two input symbols become equally likely ($q_1\to1/2$), while $L_Z^{(0.9)}$ stays at nine.

To see why, consider the inputs recorded on the steps when the output is 1 (Sec.~\ref{sec:weak-weight-length}).
In one of the two possible patterns, output 1 occurs only with input 0 on even steps and only with input 1 on odd steps.
In the other, the roles of the inputs are reversed.
At uniform weights, the probability of output 1 on a given step is half the probability of the input that produce it.
At $q_1=1/2$, the effects of the two inputs cancel, making output 1 equally likely on even and odd steps.
Both patterns therefore give IID outputs with $P(Y_t=1)=1/4$.
Increasing $q_1$ to $0.51$ breaks this balance.
In the first pattern, the probability of output 1 falls to $(1-q_1)/2=0.245$ on even steps and rises to $q_1/2=0.255$ on odd steps.
In the other pattern, these probabilities are reversed.
In either pattern, output 1 still occurs on average once every four steps.

The joint observer needs only one occurrence of output 1 to tell the two patterns apart.
The output observer, however, must determine whether output 1 is more likely on even or odd steps.
The even-odd probability difference is only $0.01$.
Even with 256 observations per side, $\EYL[256]$ is still close to zero, while $\EZL[256]$ is already close to one bit.
The finite-window gain is $0.999$~bit, although the infinite-record gain $\Egain$ is zero as shown in Fig.~\ref{fig:bias-time}(a,b).

As $L$ increases, the range of $q_1$ for which $\EYL<0.9$~bit narrows around the cancellation point $q_1^*=1/2$ [Fig.~\ref{fig:bias-time}(b)].
For every fixed $L$, $\EYL$ falls continuously to zero as $q_1$ approaches $1/2$.
In the infinite-record limit, however, $\EY$ jumps from zero at cancellation point $q_1=1/2$ to one bit for any $q_1\ne1/2$ (Appendix~\ref{app:input-drops}).

In our binary two-state catalogue, $g_{5061}$ is one of 27 graphs in which $\EY$ jumps by one bit at cancellation and the observation time for outputs alone diverges as we approach cancellation (see Fig.~\ref{fig:bias-time}(c)).
Each graph has a single cancellation point $q_1^*$, equal to $1/2$ for 15 graphs and to $1/3$ or $2/3$ for the 6 and 6 each.
In all 27 graphs, $\EY=0$ and $\EZ=1$~bit at $q_1=q_1^*$.
On either side, $\EY=\EZ$ and both approach one bit as $q_1\to q_1^*$.
The infinite-record gain is therefore one bit at $q_1^*$ and zero elsewhere (Appendix~\ref{app:input-drops}).

In all 27 graphs, the outputs tell us when the state switches, so we can group the observations by state without knowing which state is which.
The difference in the probabilities of output 1 between the two groups of observations is proportional to $|q_1-q_1^*|$.
As in Sec.~\ref{sec:weak-weight-length}, $L_Y^{(0.9)}$ therefore grows as $|q_1-q_1^*|^{-2}$, while $L_Z^{(0.9)}$ stays bounded (See Fig.~\ref{fig:bias-time}(d) and Appendix~\ref{app:input-drops}).
Thus the observation length ratio $L_Y^{(0.9)}/L_Z^{(0.9)}$ can also grow without bound while the infinite-record gain remains zero.
All 12 graphs in which only $\EY$ jumps under weak weight perturbations (Table~\ref{tab:weak-weight-responses}) have $q_1^*=1/2$ and also exhibit this divergence when we vary the input distribution.

Figure~\ref{fig:bias-time}(d) shows substantial savings in observation time even away from cancellation.
At $q_1=q_1^*\pm0.10$, the output observer needs at least 36 times as many observations as the joint observer to reach $0.9$~bit in all 27 graphs.

Moving further away from cancellation, however, does not always shorten the observation time required for outputs alone.
The difference in output probabilities between the two states grows, but both $\EY$ and $\EZ$ may decrease.
In 16 of the 27 graphs, both can fall below $0.9$~bit for some $q_1$ (Appendix~\ref{app:input-drops}).
In $g_{1244}$, for example, the next state is simply the current input, $S_{t+1}=X_t$.
As we increase $q_1$ above the cancellation point $q_1^*=1/2$, the device spends more time in state 1.
The uncertainty about the state therefore decreases, reducing both $\EY$ and $\EZ$ (Appendix~\ref{app:input-drops}).

When $\EY=1$~bit, the fixed target $e=0.9$~bit and the relative target $e=0.9\EY$ coincide.
As $\EY$ decreases, however, the two targets can lead to opposite trends in observation time.
In $g_{1244}$, increasing $q_1$ from $0.67$ to $0.68$ shortens the time required for the output observer to reach the relative target.
Yet the same output observer needs $L=77$ instead of $L=68$ to reach the fixed target.
This is because $\EY$ at $q_1=0.68$ is only slightly above $0.9$~bit, so reaching the fixed target requires almost all the predictive information in the output record.
At $q_1=0.70$, both $\EY$ and $\EZ$ fall below $0.9$~bit, so neither record can reach the fixed target, however long the observation.

\section{Conclusions and Discussion}
Both observers in Fig.~\ref{fig:observation-records}(b) record every output of the same physical system.
Observer $Z$ also records the inputs.
We have asked how much predictive information this adds in a given observation time and how much time it saves in reaching a given level of predictive information.

Two devices driven by the same input distribution can give exactly the same probability for every output sequence.
They therefore have the same output predictive information $\EY$, but their joint predictive information $\EZ$ can differ.
From the outputs alone, we cannot tell the two devices apart.
The input-record gain can be zero in one device and one bit in the other.

We combined exhaustive enumeration of transition structures with an efficient method for calculating predictive information in long records.
At uniform inputs and conditional uniform weights, recording the inputs adds predictive information in 78\% of the 1,540 devices in our binary two-state catalogue.
For most devices, we can find another device with the same output law but a different input-record gain.

Recording the inputs can considerably shorten the observation time $L$ even when the infinite-record gain $\Egain$ is zero.
With only 16 observations per side, recording the inputs can add nearly one bit of predictive information.

We also asked whether the gain can vary with $q_1$ while the output law stays fixed for all $0<q_1<1$.
At conditional uniform weights, this is impossible in our binary two-state catalogue.
For non-IID outputs, our three-state catalogue contains only one such transition structure up to input and output relabeling.

An experimenter can assess the value of recording the inputs without storing the entire input sequence.
Suppose we know the output law for every $0<q_1<1$.
This alone may not determine the gain at uniform inputs.
At uniform inputs, the experimenter can also count how often each input-output pair occurs to estimate $P(X_t,Y_t)$.
In our binary two-state catalogue at conditional uniform weights, combining these probabilities with the output laws determines both the gain and the observation time saved at uniform inputs (Table~\ref{tab:bias-boundaries}).

At a single setting, even knowing the output law and the infinite-record gain may not tell us how much time we can save.
We found two devices with the same output law and zero infinite-record gain.
Recording the inputs shortens the time needed to reach $0.9$~bit by a factor of about $1.5$ in one device and $7{,}000$ in the other.

Even in a single device, the time saved can grow without bound while the infinite-record gain stays at zero.
In some two-state devices, we can see this by making the two input probabilities nearly equal.
Halving the difference between them roughly quadruples the observation time required for outputs alone.
With the inputs recorded, the required observation time stays bounded.
The same inverse-square scaling for outputs alone can occur when we vary the response probabilities.

At equal input probabilities, the infinite-record gain in these devices jumps from zero to one bit.
At any fixed observation length, however, the gain varies continuously with the input probabilities.
As we observe for longer, the range of $q_1$ over which recording the inputs adds nearly one bit narrows around $1/2$.
This recalls finite-size scaling \cite{fisherbarber1972}, with the observation length playing the role of system size.
Both inputs and both outputs remain possible at the jump.
In a model of crystal stacking, by contrast, predictive information jumps when one symbol disappears \cite{estevezrams2017}.

There is a limit to what an experimenter can learn by reanalyzing the same measurements.
For either record $V=Y$ or $Z$, let $f$ and $g$ be observables of the past and future windows of length $L$, respectively.
For our classical devices, the data-processing inequality \cite{coverthomas2006,morawski2025} and Eqs.~\eqref{eq:block-excess} and~\eqref{eq:constraint} give
\begin{equation}
I\bigl(f(V_{-L:0}):g(V_{0:L})\bigr)
\leq \mathcal E_V^{(L)}
\leq \mathcal E_V
\leq H(\pi).
\label{eq:finite-observable-bounds}
\end{equation}
For a given record, no choice of these observables can shorten the windows needed to reach $0.9$~bit in Figs.~\ref{fig:weak-weight-response}(c) and~\ref{fig:bias-time}(a,d).
Conversely, the mutual information between any two such observables provides an experimental lower bound on predictive information without requiring knowledge of the underlying physical system.

An experimenter can therefore place a lower bound on the entropy of the device's internal state without observing it directly.
In an Ising strip, the entropy of a transverse row bounds the mutual information between the two halves \cite{laugrassberger2013}.
The state at the past-future boundary plays the same role in our classical devices.

Consider a classical simulator that uses fresh randomness at each step.
For exact sequential simulation, the lower bound on memory entropy is $\EY$ for the output law and $\EZ$ for the joint law.
The difference between these bounds is precisely the input-record gain.
The actual memory costs need not differ by that amount.

Quantum simulators can use less memory entropy than classical predictive models for both autonomous stochastic processes \cite{gu2012,palsson2017,binder2018,ghafaritrajectories2019} and input-output processes \cite{thompson2017,elliott2022}.
The memory saving can depend on whether we reproduce the device's response to the inputs or only its output law \cite{kechrimparis2025}.
An observer, however, can determine the input-record gain from the joint law alone, without knowing how the device is physically implemented.

With fresh independent inputs, $\EZ$ is a lower bound on the memory entropy of any classical or quantum device that generates the joint law exactly, one step at a time \cite{kechrimparis2025,holevo1973,suen2022}.
The gap $H(\pi)-\EZ$ in Fig.~\ref{fig:state-entropy-gaps} therefore bounds the possible saving relative to each classical device.
A zero gap rules out any saving in memory entropy, while a positive gap alone does not guarantee one.

The two observers in Fig.~\ref{fig:observation-records}(b) represent the extremes of access to the inputs.
In sequential quantum measurements \cite{leupold2018,cabello2018}, one could retain every outcome but only some of the settings and test whether much of the time saving survives when little of the gain remains.

Watching the outputs for longer can help us detect a weak correlation, but it cannot bring back one erased by averaging over the inputs.
Even when both observers can reach the same level of predictive information, recording the inputs can shorten the required observation time by an arbitrarily large factor.

\begin{acknowledgments}
The authors thank Aoi Hayashi, William John Munro, and David Elkouss for helpful discussions.
OIST computing resources were used for the numerical study.
ChatGPT and Codex are used to assist with the research and manuscript preparation.
\end{acknowledgments}

\appendix

\section{Internal states and predictive information}

\subsection{Internal states and causal states}
\label{app:history-models}
Internal states need not correspond one-to-one to causal states because an observed history can leave several internal states possible.
A causal state groups histories with the same response law for every prescribed future input sequence \cite{shalizi2001,barnett2015,thompson2017}.
To predict the response after a history, we average the state-conditioned response laws using the posterior state probabilities.
Unifilarity specifies how each possible current state updates given an input-output pair.
Distinct internal states can also have the same response law, as in the coin model at uniform weights in Sec.~\ref{sec:weighted-minimality}.

\subsection{Predictive equivalence under uniform weights}
\label{app:uniform-predictive-equivalence}
Under conditional uniform weights, two states have the same response law exactly when they allow the same finite input-output sequences.
By unifilarity, a common prefix determines a successor from each starting state.
If these successors allowed different outputs for the same next input, appending an input-output pair allowed from only one successor would distinguish the starting states.
Under conditional uniform weights, the factors $1/d(s,x)$ in Eq.~\eqref{eq:path} therefore agree at every step, and the two response laws coincide.
Conversely, a sequence allowed from only one state has positive conditional probability from that state and zero from the other.
Appendix~\ref{app:ccp-construction} gives the corresponding finite refinement test.

For complete transition tables, every factor in Eq.~\eqref{eq:path} is $1/b$, giving probability $b^{-L}$ for every output word of length $L$ from any state under any prescribed input word.

\subsection{A two-state criterion for predictive information}
\label{app:state-identification}
We give a two-state criterion for when predictive information is zero or equals $H(\pi)$, together with a finite-window bound on state uncertainty.
For a stationary two-state device with IID inputs, let $v$ denote an output $y$ for $V=Y$ or an input-output pair $(x,y)$ for $V=Z$.
Suppose the current state and $v$ together determine the next state, and that each observation possible from both states takes them to different successors.

Let $a_s(v)=P(V_t=v\mid S_t=s)$ be the probability of observing $v$ in state $s$.
If $a_0=a_1$, the probabilities of the next observation are independent of the past, so the record is IID and $\mathcal E_V=0$.
Otherwise the overlap $c=\sum_v\sqrt{a_0(v)a_1(v)}$ is less than one.
Write $P_s(w)$ for the probability of word $w$ from state $s$.
After any prefix possible from both starting states, the paths still occupy states 0 and 1 in some order, so summing over the next observation contributes the same overlap factor $c$.
This argument uses the transfer-matrix idea of Ref.~\cite{yang2020distinguishability}.
Thus
\begin{equation}
 \sum_{|w|=L}\sqrt{P_0(w)P_1(w)}=c^L .
 \label{eq:input-driving-output-affinity}
\end{equation}
The minimum probability of an incorrect starting-state estimate is $\sum_{|w|=L}\min_s\{\pi(s)P_s(w)\}\leq c^L/2$.
The past block gives the same error bound for $S_{-L}$, from which the observations in the block determine $S_0$.
As $L\to\infty$, both the past and the future therefore determine $S_0$ almost surely.
Thus $\mathcal E_V=H(\pi)$ by Sec.~\ref{sec:weighted-example}.

\section{Graph representation and enumeration}
\label{app:ccp}
A direct way to enumerate the binary two-state graphs is to list all input-enabled transition tables with labeled states.
Each of the four state-input rows has two slots, one for each output.
Each slot can be empty or point to either state.
At least one output must be allowed in each row, so there are $3^2-1=8$ choices per row and $8^4=4{,}096$ labeled tables in total.
We can then apply the family conditions in Table~\ref{tab:rules} and retain one representative from each class of tables that differ only by state relabeling.
The canonical construction in Appendix~\ref{app:ccp-construction} builds these classes one edge at a time.

\subsection{Decoding graph IDs}
\label{app:ccp-decoding}
For fixed $(n,a,b)$, write the graph ID $k$ in base $n+1$ and pad it with leading zeros to give $nab$ digits.
Read the digits in source-state, input, and output order, with the output index changing fastest.
A digit $0$ marks an absent transition, and a digit $j+1$ specifies destination $s_j$.

\begin{figure*}[tp]
\centering
\includegraphics[width=\textwidth]{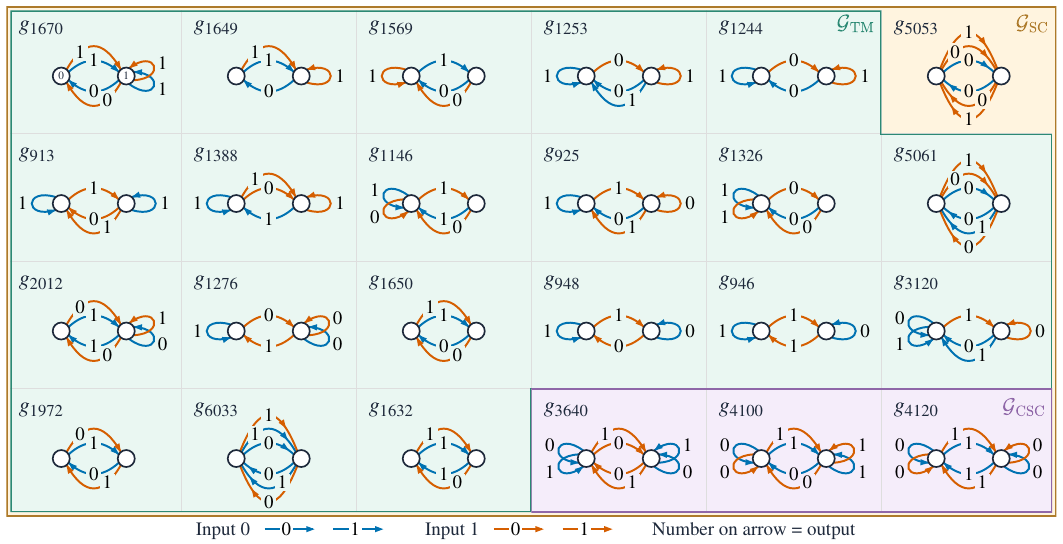}
\caption{Twenty-four selected strongly connected graphs from the $(n,a,b)=(2,2,2)$ catalogue, including all two-state graphs identified by ID in the main text and those highlighted in Fig.~\ref{fig:memory-catalogue}.
Green and purple regions indicate membership in $\GTM$ and $\GCSC$, respectively, and yellow indicates the remaining strongly connected graphs.
The left and right vertices represent states $0$ and $1$, respectively, as labeled in the top-left graph.}
\label{fig:gallery-io}
\end{figure*}

For example, the transition table of the $(2,2,2)$ graph $g_{1670}$ in Fig.~\ref{fig:gallery-io} has eight slots.
Since $1670=(02021212)_3$, put the pairs $02$, $02$, $12$, and $12$ into the four state-input rows:
\begin{center}
\begin{tabular}{@{}cccc@{}}
\toprule
Source state & Input & Output $0$ & Output $1$\\
\midrule
$s_0$ & $0$ & $\bot$ & $s_1$\\
$s_0$ & $1$ & $\bot$ & $s_1$\\
$s_1$ & $0$ & $s_0$ & $s_1$\\
$s_1$ & $1$ & $s_0$ & $s_1$\\
\bottomrule
\end{tabular}
\end{center}
For instance, the pair $02$ specifies that at state $s_0$, input $0$ allows only output $1$, with destination $s_1$.

\subsection{Graph encoding and canonicalization}
\label{app:ccp-encoding}
We assign each graph a single ID by taking the smallest integer encoding over all state relabelings.
To encode a labeled table, read its slots in the order given in Appendix~\ref{app:ccp-decoding} and interpret the digits as a base-$(n+1)$ integer.
For a related string encoding of complete deterministic automata, see Ref.~\cite{almeida2007}.
Each relabeling changes the source and destination labels of the states while keeping the input and output labels fixed.
The table with the smallest encoding is the canonical table.
Two graphs have the same canonical ID exactly when they are state-isomorphic.

The labeling shown in Appendix~\ref{app:ccp-decoding} gives $1670$.
Exchanging $s_0$ and $s_1$ gives $(21210101)_3=5680$.
The smaller integer is the canonical ID, so the graph is $g_{1670}$.

\subsection{Canonical construction and graph enumeration}
\label{app:ccp-construction}
We can exhaustively enumerate the graph classes efficiently using McKay's canonical construction-path method \cite{mckay1998} starting from an empty transition table.
To obtain the canonical parent of a nonempty graph, remove the edge in the first occupied slot of its canonical table and canonicalize the remaining table.

For each retained table, we try all ways of adding one edge.
We accept a child if some state relabeling maps it to its canonical table and places the added edge in the first occupied slot of that table.
For each parent, we keep one accepted child per canonical ID.

We apply the family conditions in Table~\ref{tab:rules} when recording graphs for the catalogue and continue extending partial tables that fail those conditions.
For $(n,a,b)=(3,2,2)$, we obtain $1{,}352{,}988$ graphs in $\GSC$ for the comparison in Sec.~\ref{sec:memory-equivalence}.

To test membership in $\GTM$, we start with all states of a strongly connected graph in one block.
At each round, we split states within a block if they differ in which input-output pairs are allowed or in which block an allowed transition reaches.
Each round checks allowed sequences one step further.
Once the partition stops changing, states in the same block have identical response laws at uniform weights (Appendix~\ref{app:uniform-predictive-equivalence}).
The graph belongs to $\GTM$ if every final block contains one state.

\begin{figure}[tp]
\centering
\includegraphics[width=\columnwidth]{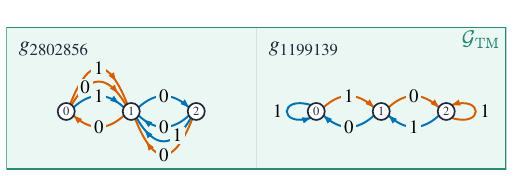}
\caption{Selected graphs from the $(n,a,b)=(3,2,2)$ catalogue, using the arrow colors and output labels of Fig.~\ref{fig:gallery-io}. Both belong to $\GTM$.}
\label{fig:gallery-322}
\end{figure}

\section{Numerical methods and process comparison}
\label{app:memory}\label{app:memory-methods}

\subsection{Observation matrices and sequence probabilities}
\label{app:observation-matrices}
In most calculations, we use observation matrices to compute sequence probabilities for both the output record and the joint input-output record.
For exogenous IID inputs, $A_{xy}(s,s')$ is the probability of observing the pair $(x,y)$ and reaching state $s'$, given that the current state is $s$.
For the output record, we sum over the inputs to obtain $B_y$ \cite{jurgens2020}:
\begin{align}
 A_{xy}(s,s')&=q_x\,p(y\mid s,x)\mathbf1[\delta(s,x,y)=s'],\\
 B_y&=\sum_x A_{xy}.
\end{align}

Summing over all input-output pairs gives the state transition matrix $T=\sum_{x,y}A_{xy}$.
We obtain the stationary distribution $\pi$ by solving $\pi T=\pi$ with $\sum_s\pi(s)=1$.

For each recorded observation $v$, use $C_{(x,y)}=A_{xy}$ for an input-output pair and $C_y=B_y$ for an output alone.
The probability of a sequence $\mathbf v=v_0\cdots v_{m-1}$ is
\begin{equation}
 P_V(\mathbf v)=\pi C_{v_0}\cdots C_{v_{m-1}}\mathbf1.
 \label{eq:observation-product}
\end{equation}
The product starts from $\pi$ and sums over the intermediate states.
Multiplying by the column vector of ones $\mathbf1$ sums over the final state.

\subsection{Finite-window predictive information}
\label{app:finite-excess}
Predictive information in two windows of length $L$ can be calculated from the block entropies $H_L$ and $H_{2L}$ in Eq.~\eqref{eq:finite-window-excess}.
A direct method is to calculate the probability distribution in Eq.~\eqref{eq:observation-product} first, and then the entropy.
This works well for small $L$ and is sufficient for over half of the graphs in our catalogue, but not for special cases.
Here, we develop a numerical algorithm to calculate the predictive information to high accuracy.

The entropy chain rule gives $H_m=\sum_{j=0}^{m-1}h_j$, where $h_j=H_{j+1}-H_j$ is the conditional entropy of the next observation after $j$ observations \cite{laugrassberger2013}.
We compute $h_m$ by averaging the next-observation entropy over the posterior state distributions reached after $m$ observations.

For a posterior state distribution $\boldsymbol u$ \cite{crutchfieldellisonriechers2016}, the next observation $v$ has probability $r_v(\boldsymbol u)=\boldsymbol u C_v\mathbf1$.
When $r_v(\boldsymbol u)>0$, the updated distribution is $F_v(\boldsymbol u)=\boldsymbol u C_v/r_v(\boldsymbol u)$.
The next-observation entropy is $g(\boldsymbol u)=-\sum_v r_v(\boldsymbol u)\log_2 r_v(\boldsymbol u)$.
The transfer operator averages over one observation update is
\begin{equation}
 (\mathcal T f)(\boldsymbol u)=\sum_{v:r_v(\boldsymbol u)>0} r_v(\boldsymbol u)f\bigl(F_v(\boldsymbol u)\bigr).
\label{eq:mixed-state-operator}
\end{equation}
Starting from the stationary distribution $\pi$, $m$ applications give $h_m=(\mathcal T^m g)(\pi)$ \cite{riecherscrutchfield2018}.

For two states, write $\boldsymbol u=(u,1-u)$ and represent $f$ on a grid by $f_i=f(u_i)$.
Since the updated probability $F_v(u_i)$ can lie between nodes, we interpolate $f$ there before averaging over $v$.
This gives the matrix-vector representation $(\mathcal T f)(u_i)\simeq(M\boldsymbol f)_i$ at the selected nodes for interpolation, with
\begin{equation}
 M_{ij}=\sum_{v:r_v(u_i)>0}r_v(u_i)\,\ell_j\bigl(F_v(u_i)\bigr).
\label{eq:posterior-interpolation-matrix}
\end{equation}
Here, $\ell_j$ is the interpolation weight of node $j$.
We use barycentric interpolation at Chebyshev nodes \cite{berruttrefethen2004,trefethen2019} on a finite log-odds interval, with linear interpolation in probability to the pure-state endpoints.
For some calculations we use Chebyshev interpolation on subintervals of the state probability.
Interpolating $R_m=\sum_{j=0}^{m-1}M^j\boldsymbol g$ at $\pi$ gives the estimate of $H_m$.

We propagate interpolation error through the transfer calculation and include an empirical allowance for roundoff.
We vary the grid and observation length, increasing arithmetic precision when needed.
For numerical stability we require $m_{\max}\max(0,|\lambda|-1)\ll1$ for each nonconstant eigenmode of $M$, where $m_{\max}$ is the longest block length.
To identify the first length $L$ reaching a target $e$, we use numerical intervals for the finite-window predictive information.
The upper endpoint at $L-1$ must be below $e$, and the lower endpoint at $L$ must be at least $e$.

\subsection{Bounding full-record predictive information}
\label{app:full-record-bound}
A finite-window calculation gives a lower bound, $\mathcal E_V^{(L)}\leq\mathcal E_V$.
To obtain an upper bound on $\mathcal E_V$, we extend the two windows one at a time and bound the increase in predictive information at each step.

First extend the future window beyond $V_{0:L}$, keeping the past window fixed.
The added observations are generated from $S_L$, and the past can tell us about $S_L$ only through $S_0$.
Given $V_{0:L}$, data processing therefore bounds the increase by $\mathcal I_L=I(S_0:S_L\mid V_{0:L})$.
This is how much knowing $S_0$ reduces our uncertainty about $S_L$ after observing $V_{0:L}$.

With the extended future window held fixed, we now extend the past window.
The same argument gives a bound of $I(S_{-L}:S_0\mid V_{-L:0})$, which equals $\mathcal I_L$ by stationarity.
Combining the two bounds with the state-entropy bound gives
\begin{equation}
 \mathcal E_V^{(L)}\leq\mathcal E_V
 \leq\min\{H(\pi),\mathcal E_V^{(L)}+2\mathcal I_L\}.
 \label{eq:memory-block-bracket}
\end{equation}

The extra term $2\mathcal I_L$ decays geometrically if all starting states share some probability of producing the same observation and reaching the same successor state.
For the observation matrices $C_v$ of Appendix~\ref{app:observation-matrices}, this common probability mass is $\kappa=\sum_{v,s'}\min_s C_v(s,s')$.

To generate $(V_L,S_{L+1})$, choose the common update with probability $\kappa$, independently of the states and observations so far.
A draw from the common update carries no information about $S_0$ given $V_{0:L}$.
Otherwise, draw the pair from the residual distribution conditional on $S_L$.
By data processing, this draw carries at most $\mathcal I_L$.
Including the choice of update alongside the pair cannot decrease its conditional mutual information with $S_0$, so $I(S_0:V_L,S_{L+1}\mid V_{0:L})\leq(1-\kappa)\mathcal I_L$.
By the chain rule, the left-hand side is $I(S_0:V_L\mid V_{0:L})+\mathcal I_{L+1}$.
In the second term, $V_L$ is already part of the observed block.
The first term is nonnegative, so $\mathcal I_{L+1}\leq(1-\kappa)\mathcal I_L$.
Iterating from $\mathcal I_0=H(\pi)$ gives
\begin{equation}
 \mathcal I_L\leq H(\pi)(1-\kappa)^L.
 \label{eq:common-overlap-tail}
\end{equation}

To evaluate the full-record bound numerically, we calculate $\mathcal I_L$ using the posterior updates of Appendix~\ref{app:finite-excess}.
With $h(\boldsymbol u)$ the entropy of the state distribution $\boldsymbol u$ and $e_s$ a preparation concentrated on state $s$, these updates give $\mathcal I_L=(\mathcal T^L h)(\pi)-\sum_s\pi(s)(\mathcal T^L h)(e_s)$.
The first term is the uncertainty in the final state given the observations, and the second is the uncertainty remaining when the initial state is also known.

We combine the full-record bounds from Eq.~\eqref{eq:memory-block-bracket} with exact observation-law and IID tests where applicable (Appendices~\ref{app:memory-tests} and~\ref{app:iid-tests}).
For individual graphs in the binary two-state catalogue of Fig.~\ref{fig:memory-catalogue}, the intervals for $\EY$, $\EZ$ and $\Egain$ are narrower than $10^{-6}$ bit at $\boldsymbol p=\boldsymbol p_{\mathrm u}$ and $\boldsymbol q=\boldsymbol q_{\mathrm u}$.
For all graphs in the $(3,2,2)$ catalogue, the corresponding intervals are narrower than $10^{-3}$ bit. Selected examples are evaluated at higher precision and for longer $L$.

\subsection{Comparing complete observation laws}
\label{app:memory-tests}
For two models with $n_1$ and $n_2$ states and specified initial distributions, matching all word probabilities through length $n_1+n_2-1$ guarantees equality at every length \cite{kiefer2020}.
It suffices to test words of length $n_1+n_2-1$ since summing over their final symbols gives the shorter word probabilities.
When both models have two states, length three suffices.
When one model has two states and the other has three, length $2+3-1=4$ suffices.
We use exact rational arithmetic for the catalogue comparisons at conditional uniform weights and rational input probabilities.

\subsection{Testing for IID observations}
\label{app:iid-tests}
To test for IID observations we compare the model with a one-state model with the same single-symbol probabilities.
For a two-state model this requires words only through length two.
For stationary binary outputs of a two-state model, this condition reduces to $P_Y(11)=P_Y(1)^2$.
For the joint record of a stationary unifilar model with $q_x>0$ for every input and positive $\pi$, IID pairs occur exactly when $p(y\mid s,x)$ is the same at every state for each $x,y$.
By unifilarity, $S_0$ and $Z_{0:t}$ determine $S_t$, so the chain rule and stationarity give $H(Z_{0:L}\mid S_0)=L H(Z_0\mid S_0)$.
For IID pairs, $L I(S_0:Z_0)=I(S_0:Z_{0:L})\leq H(\pi)$ for every $L$.
Thus $I(S_0:Z_0)=0$, so $q_x p(y\mid s,x)$ and hence $p(y\mid s,x)$ are independent of $s$.
Conversely, state-independent pair probabilities make each pair independent of the past.

\subsection{Testing output-law identities as the input probability varies}
\label{app:bias-tests}
For binary two-state devices, six exact comparisons suffice to test whether two output laws agree throughout $0<q_1<1$.
At each of six distinct rational values of $q_1$, we compare the probabilities of all length-three output words.

Each $B_y$ is affine in $q_1$, and the stationary probabilities have affine numerators over a common affine denominator.
The product of three observation matrices therefore gives a word probability with numerator of degree at most four.
Clearing denominators in the difference of two such probabilities gives a polynomial of degree at most five.
This applies when comparing $q_1$ with $1-q_1$ or $1/2$ for one device, or comparing two devices at the same $q_1$.
Six distinct roots force each difference polynomial to vanish identically.
Appendix~\ref{app:memory-tests} then gives equality of the complete output laws throughout the interior.

\section{Predictive information across transition structures}
\label{app:additional-results}

\subsection{State entropy and predictive-information gaps}
\label{app:state-entropy-gaps}
\begin{figure}[!htbp]
\centering
\includegraphics[width=\columnwidth]{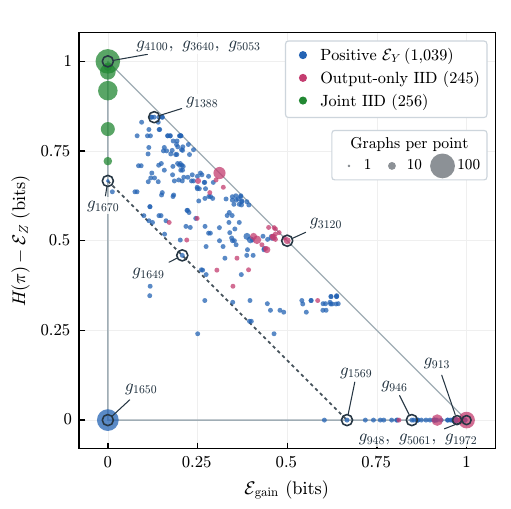}
\caption{Input-record gain $\Egain$ and the gap $H(\pi)-\EZ$ for the reference catalogue.
Colors, marker areas and highlighted graphs follow Fig.~\ref{fig:memory-catalogue}.
The dashed line connects three graphs with the same output law and state entropy (Sec.~\ref{sec:memory-equivalence}).}
\label{fig:state-entropy-gaps}
\end{figure}

Figure~\ref{fig:state-entropy-gaps} and Table~\ref{tab:state-entropy-gap-regions} show the distribution of the input-record gain and the gap $H(\pi)-\EZ$ for the 1,540 $(2,2,2)$ graphs in $\GSC$ at $\boldsymbol p=\boldsymbol p_{\mathrm u}$ and $\boldsymbol q=\boldsymbol q_{\mathrm u}$.

\begin{table}[!htbp]
\caption{Graph counts in the four disjoint regions of Fig.~\ref{fig:state-entropy-gaps}, with the same stationary preparation, $\boldsymbol p=\boldsymbol p_{\mathrm u}$ and $\boldsymbol q=\boldsymbol q_{\mathrm u}$.
A gap is treated as zero when its numerical upper bound is below $10^{-6}$ bit.}
\label{tab:state-entropy-gap-regions}
\centering\small
\setlength{\tabcolsep}{4pt}
\begin{tabular}{@{}lrrr@{}}
\toprule
Condition & $\GTM$ & $\GSC\setminus\GTM$ & Total\\
\midrule
$H(\pi)=\EZ=\EY$ & 77 & 0 & 77\\
$H(\pi)>\EZ=\EY$ & 2 & 256 & 258\\
$H(\pi)=\EZ>\EY$ & 279 & 0 & 279\\
$H(\pi)>\EZ>\EY$ & 926 & 0 & 926\\
\midrule
Total & 1,284 & 256 & 1,540\\
\bottomrule
\end{tabular}
\end{table}

When the numerical estimates are rounded to six decimal places, adding the third dimension $H(\pi)$ to the coordinates $(\EY,\Egain)$ of Fig.~\ref{fig:memory-catalogue} increases the number of groups from $275+1$ to $275+6$ by splitting only the group at the origin into six groups.

\subsection{Graphs with $\Egain=0$}
\label{app:zero-gain}
For IID inputs, we test independence of the records by comparing $P_Z(\mathbf x,\mathbf y)$ with the product law $P_Y(\mathbf y)\prod_{t=0}^{L-1}q_{x_t}$.
The product law has a two-state representation, so an exact length-three comparison suffices (Appendix~\ref{app:memory-tests}).
Seven of the 79 graphs with $\EY=\EZ>0$ pass this test.
In each of the remaining 72 graphs, the output record satisfies the state-identification criterion of Appendix~\ref{app:state-identification}.

\subsection{Differences in $\Egain$ at fixed output law}
\label{app:gain-prevalence}
We use the exact tests of Appendices~\ref{app:memory-tests} and~\ref{app:bias-tests} to group graphs by the equalities specified in Sec.~\ref{sec:memory-equivalence} and Table~\ref{tab:bias-boundaries}.
Graphs with the same $P_Y$ have the same $\EY$, so we test for different gains using the intervals for $\EZ$ (Appendix~\ref{app:full-record-bound}).
Disjoint intervals establish different gains.
For the output-law class counts in Sec.~\ref{sec:memory-equivalence}, the remaining groups with at least two members have equal gains because their joint records are IID, have the same law up to a symbol permutation, or have $\EZ$ equal to a common $H(\pi)$ (Appendix~\ref{app:state-identification}).

For each matching condition, we use the $\EZ$ intervals to bound the absolute difference in $\Egain$ for every qualifying pair with non-IID outputs.
Taking the largest lower bound and the largest upper bound over these pairs brackets the maxima reported in Sec.~\ref{sec:memory-equivalence} to three decimal places in both catalogues.

\subsection{Zero and positive gains for one output law}
\label{app:zero-positive}
Only one of the 105 non-IID output-law classes in the binary two-state catalogue contains graphs with both zero and positive input-record gains.
We count each output law together with its output complement.
Of the five graphs that generate the law of $g_{1670}$ in Eq.~\eqref{eq:matched-output-law}, one has zero gain, two have the smaller positive gain, and two have the larger one.
Section~\ref{sec:memory-equivalence} presents one representative at each gain value.
Five more graphs generate the output complement with the same split, so the three marked positions in Fig.~\ref{fig:memory-catalogue} contain two, four, and four graphs, respectively.

\section{Sensitivity to weights}

\subsection{Direction of jumps and a continuity criterion}
\label{app:jump-direction}
On a fixed strongly connected support, the stationary distribution and finite-word probabilities vary continuously with the weights.
For a fixed window length $L$, taking $\sigma\to0^+$ in Eq.~\eqref{eq:memory-block-bracket} therefore places every limiting value of $\mathcal E_V(\sigma)$ between $\mathcal E_V^{(L)}(0)$ and $\mathcal E_V^{(L)}(0)+2\mathcal I_L(0)$.

As $L\to\infty$, the lower bound tends to $\mathcal E_V(0)$, ruling out a downward jump from uniform weights.
If the conditional-information tail $\mathcal I_L(0)$ tends to zero, the upper bound tends to the same value and $\mathcal E_V(\sigma)$ is continuous at $\sigma=0$.
Equation~\eqref{eq:common-overlap-tail} guarantees this decay whenever the common overlap $\kappa(0)$ is positive.

\subsection{Values and limits in the jump survey}
\label{app:weak-weight-survey}
The twelve values and limits of $\EY$ and $\EZ$ in Table~\ref{tab:weak-weight-responses} follow from three arguments.
The exact IID test gives the five zeros at uniform weights, state identification gives the six one-bit values and limits, and continuity gives the sole zero limit.

At uniform weights and inputs, the exact test of Appendix~\ref{app:iid-tests} gives IID outputs in all 55 graphs and IID joint records in the 43 graphs with a jump in $\EZ$.

The one-bit entries arise when each half-record identifies the boundary state.
For each record with a one-bit limit, the fixed support satisfies the state-update condition of Appendix~\ref{app:state-identification}, so a symbol possible from both states preserves their distinction.
For a record with a jump in $\mathcal E_V$ at uniform weights, the states have the same symbol probabilities, and the updates preserve or swap the states with the same probabilities from either state.
The stationary distribution is therefore uniform.
An adjustable response weight changes one state's symbol probabilities, so almost every fixed perturbation direction separates the two distributions at order $\sigma$.
Appendix~\ref{app:state-identification} then gives $\mathcal E_V(\sigma)=H(\pi_\sigma)\to1$~bit.
In the 12 graphs in which only $\EY$ jumps, the same uniform stationary distribution applies to the joint record, and the states already have different joint symbol probabilities at $\sigma=0$.
This gives $\EZ(0)=1$~bit and the same one-bit limit.

The sole zero limit is for $\EY$ in the 28 graphs with a jump only in $\EZ$.
Their output matrices give $\kappa(0)>0$ in exact arithmetic, so Eq.~\eqref{eq:common-overlap-tail} and Appendix~\ref{app:jump-direction} give continuity to the IID value.

Of the 55 graphs with jumps, 15 have complete transition tables.
Only $\EZ$ jumps in 12 of these 15 graphs, and both $\EY$ and $\EZ$ jump in the other three.

\subsection{Scaling of observation lengths near a jump}
\label{app:intermediate-gain}
At uniform weights and inputs, the two states give the same probability for every output in all 55 graphs in Table~\ref{tab:weak-weight-responses}.
That is, for $V=Y$ and all $v$,
\begin{equation}
 P(V_t=v\mid S_t=0)=P(V_t=v\mid S_t=1).
 \label{eq:jump-observation-equality}
\end{equation}
Of these 55 graphs, only the 43 outside $\GTM$ satisfy Eq.~\eqref{eq:jump-observation-equality} for $V=Z$ (Appendix~\ref{app:weak-weight-survey}).
Thus, for each record whose predictive information jumps, $V_t$ and $S_t$ are independent at uniform weights and $I(S_t:V_t)=0$.

By the Markov chain $\overleftarrow V\to S_0\to\overrightarrow V$ in Sec.~\ref{sec:weighted-example} [Eq.~\eqref{eq:boundary-markov-chain}], the past and future windows of length $L$ cannot share more information than the future window carries about $S_0$.
Each new observation adds at most $I(S_t:V_t)$ bits about $S_0$ on average, since its distribution depends on the past only through the current state $S_t$.
The chain rule and stationarity then give \mbox{$\mathcal E_V^{(L)}\leq I(S_0:V_{0:L})\leq L\,I(S_t:V_t)$}.

Since mutual information is nonnegative, $I(S_t:V_t)$ is at a minimum at uniform weights.
With the allowed transitions fixed, it varies smoothly under small perturbations in either direction.
The linear term therefore vanishes, giving $I(S_t:V_t)=O(\sigma^2)$.
It follows that a window much shorter than $\sigma^{-2}$ cannot reach $0.9$~bit.

An observation length of order $\sigma^{-2}$ also suffices.
Along almost every fixed perturbation direction in Eq.~\eqref{eq:weak-weight-path}, the two states' observation probabilities differ by order $\sigma$ (Appendix~\ref{app:weak-weight-survey}).
Their overlap $c$ in Appendix~\ref{app:state-identification} therefore satisfies $1-c=\Theta(\sigma^2)$.
For $L$ a sufficiently large multiple of $\sigma^{-2}$, the error bound $c^L/2$ is small.
Each window then identifies the same boundary state $S_0$ with high probability.
Since the two states are almost equally likely, the windows share nearly one bit.
Thus $L_V^{(0.9)}=\Theta(\sigma^{-2})$.

As $\sigma\to0^+$, let $L$ grow without bound but more slowly than $\sigma^{-2}$.
Whenever $\mathcal E_V$ jumps, the upper bound $L\,I(S_t:V_t)$ then gives $\mathcal E_V^{(L)}=O(L\sigma^2)\to0$.
When only $\EY$ jumps, $\EZ=1$~bit at uniform weights (Appendix~\ref{app:weak-weight-survey}).
By continuity at fixed window length and monotonicity in $L$, $\EZL\to1$~bit and hence $\EgainL\to1$~bit.
When $\EZ$ jumps, $0\leq\EgainL\leq\EZL\to0$.

\subsection{Numerical results for observation lengths and finite-window gains}
\label{app:finite-weight-scaling}
The nearly one-bit gain in Eq.~\eqref{eq:finite-input-gap} occurs in all 12 graphs in which only $\EY$ jumps.
For each graph, we consider the three perturbation directions and three amplitudes in Sec.~\ref{sec:memory-controls}\,A.
In every case, $\EgainL$ first exceeds $0.99$~bit at $L=15$ or $16$.
At $L=16$, the gains range from $0.9918$ to $0.9948$~bit.

Under the matched perturbations of Sec.~\ref{sec:memory-controls}\,A, $g_{5053}$ and $g_{5061}$ require the same observation length to reach $0.9$~bit of output predictive information but very different lengths to reach the same level of joint predictive information (Table~\ref{tab:matched-weight-lengths}).
At uniform weights, $\EZL[8]<0.9<\EZL[9]$ for $g_{5061}$, the finite-window continuity keeps the crossing at $L=9$ for sufficiently small $\sigma$.

\begin{table}[!htbp]
\caption{Observation lengths and finite-window gains under matched perturbations at $\sigma=0.01$.
Observation lengths are determined using the criterion in Appendix~\ref{app:finite-excess}.}
\label{tab:matched-weight-lengths}
\centering\small
\begin{tabular*}{\columnwidth}{@{\extracolsep{\fill}}lccc@{}}
\toprule
Graph & $L_Y^{(0.9)}$ & $L_Z^{(0.9)}$ & $\EgainL[16]$ (bits)\\
\midrule
$g_{5053}$ & $63{,}699$ & $42{,}289$ & $1.4\times10^{-6}$\\
$g_{5061}$ & $63{,}699$ & $9$ & $0.994$\\
\bottomrule
\end{tabular*}
\end{table}

\begin{figure}[t]
\centering
\includegraphics[width=\columnwidth]{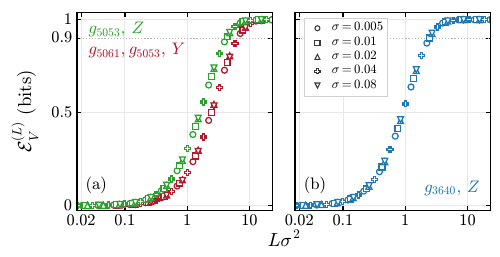}
\caption{Collapse of the finite-window predictive information $\mathcal E_V^{(L)}$ versus $L\sigma^2$.
The red markers in (a) show $\EYL$ for both graphs under matched perturbations.
The legend in (b) applies to both panels.}
\label{fig:weight-recovery-collapse}
\end{figure}

The inverse-square scaling of the required observation length extends beyond the $0.9$-bit target in Fig.~\ref{fig:weak-weight-response}(c).
For each graph in Fig.~\ref{fig:weight-recovery-collapse}, we vary $\sigma$ along the same fixed perturbation direction as in Fig.~\ref{fig:weak-weight-response}(c).
For each record shown, the curves at five perturbation amplitudes nearly coincide when plotted against $L\sigma^2$, consistent with the analytical argument in Appendix~\ref{app:intermediate-gain}.
Figure~\ref{fig:weight-recovery-collapse}(b) illustrates this collapse for $g_{3640}$, whose joint predictive information $\EZL$ rises from near zero to nearly one bit as $L$ increases.

\section{Effects of input distribution}

\subsection{Gain under exchange of input probabilities}
\label{app:input-reflection}
Using the six-point test of Appendix~\ref{app:bias-tests}, we find that 182 graphs in our binary two-state catalogue satisfy Eq.~\eqref{eq:reflected-driving-law} at conditional uniform weights.
For each of these graphs, exchanging the input probabilities preserves the complete output law.
Any change in gain therefore comes from a change in $\EZ$.
For 24 graphs, the numerical intervals for $\EZ$ at $q_1=1/4$ and $3/4$ do not overlap (Appendix~\ref{app:full-record-bound}).

For the remaining 158 graphs, the joint laws at $q_1$ and $1-q_1$ agree after exchanging the input labels and, where necessary, the output labels.
For each graph, the same relabeling works at all six settings.
Since the joint observation matrices $A_{xy}$ are also affine in $q_1$, Appendix~\ref{app:bias-tests} gives agreement throughout $0<q_1<1$.
Relabeling preserves $\EZ$, so the gain is unchanged under the exchange.

Of the 24 graphs in which the gain can change, only four can produce IID outputs at some $0<q_1<1$ (Appendix~\ref{app:iid-tests}).
All four have the same transition structure as $g_{1253}$ up to input and output relabeling.
In $g_{1253}$, the IID test gives $q_1=1/3$ and $2/3$, both with $P(Y_t=1)=2/3$.
The numerical bounds on $\EZ$ confirm that the gains differ at these two settings as well [Fig.~\ref{fig:memory-inputs}(b,c)].

\subsection{Gain when the output law is independent of $q_1$}
\label{app:three-state-driving}
At conditional uniform weights, we find 139 binary two-state graphs whose output law remains unchanged as $q_1$ varies over $0<q_1<1$ (Appendix~\ref{app:bias-tests}).
At each of the six settings in this test, we compare the joint law with the product of the input law at $q_1$ and the fixed output law at $q_1=1/2$ (Appendix~\ref{app:zero-gain}).
In all 139 graphs, the input and output records are independent throughout the interval.
Since the inputs are IID, $\EYL=\EZL$ for every $L$.

For three states, we apply both tests to words of length five (Appendix~\ref{app:memory-tests}).
The stationary probabilities have numerators and a common denominator of degree at most two in $q_1$.
With the output law at $q_1=1/2$ as the reference, clearing denominators gives polynomials of degree at most seven.
Eight distinct rational values of $q_1$ therefore suffice.

In the binary three-state catalogue, 216 graphs have a non-IID output law that is independent of $q_1$.
The input and output records are independent in 212 of them.
The remaining four graphs differ only in their input and output labels.

For $g_{2802856}$ (Fig.~\ref{fig:gallery-322}), we need only identify the output law at $q_1=1/2$.
The exact comparison in Appendix~\ref{app:memory-tests} shows that the outputs alternate between a fixed zero and an independent uniform draw from $\{0,1\}$.
The infinite past and future each almost surely contain a 1, which tells us whether the random draws occur on even or odd steps.
The two possibilities are equally likely, and the past and future are independent given this choice.
Thus $\EY=1$~bit throughout $0<q_1<1$.

Yet the numerical intervals for $\EZ$ at two interior values of $q_1$ do not overlap (Appendix~\ref{app:full-record-bound}).
The gain therefore varies in all four graphs.

\subsection{Inferring the gain and observation lengths at uniform inputs}
\label{app:gain-prevalence-sweep}
To establish the zero in Table~\ref{tab:bias-boundaries}, we compare devices in our binary two-state catalogue whose output laws agree at each $0<q_1<1$.
The common output law may vary with $q_1$.
We group these devices by their single-step distribution $P(X_t,Y_t)$ at $q_1=1/2$.
At uniform inputs, the common output law already fixes $\EYL$ for every $L$.

Within each group, we compare the probabilities of all length-three joint words at uniform inputs using exact arithmetic (Appendix~\ref{app:memory-tests}).
The joint laws agree directly, after relabeling the input-output pairs, or after reversing the order of the pairs in each word.
The length-three test also applies in the last case because the reversed stationary process has a two-state representation.
Both operations preserve every block entropy and hence $\EZL$ for every $L$ [Eq.~\eqref{eq:finite-window-excess}].
Thus all devices in the group give the same gain at uniform inputs and, for any target $e$, the same $L_Y^{(e)}$ and the same $L_Z^{(e)}$.

For the other three entries in Table~\ref{tab:bias-boundaries}, we compare the numerical intervals for $\EZ$ and the joint laws as in Appendix~\ref{app:gain-prevalence}.
In each group where these comparisons leave equality unresolved, the graphs have the same state entropy $H(\pi)$.
Appendix~\ref{app:state-identification} gives $\EZ=H(\pi)$ for every graph in the group.

\subsection{Observation lengths near input cancellation}
\label{app:input-drops}
To identify the 27 graphs in Fig.~\ref{fig:bias-time}(c), we require each output to specify whether the state switches.
At conditional uniform weights, we select graphs for which $p(1\mid0,x)-p(1\mid1,x)$ has opposite signs for the two inputs.
The input average of this difference is linear in $q_1$ and zero at a unique $q_1^*$.
Of the 15 graphs with $q_1^*=1/2$, three are deterministic and have no weights to vary.
In the other 12, only $\EY$ jumps under weak weight perturbations (Table~\ref{tab:weak-weight-responses}).

At cancellation, the two states give identical output probabilities and hence the same probability of switching.
They are therefore equally likely, although the probabilities of the input-output pairs still differ between states.
Appendix~\ref{app:state-identification} then gives $\EY=0$ and $\EZ=1$~bit at cancellation, and $\EY=\EZ=H(\pi)$ on either side.
The inverse-square argument of Appendix~\ref{app:intermediate-gain} applies to the outputs with $|q_1-q_1^*|$ in place of $\sigma$ (Table~\ref{tab:observation-lengths}).
By continuity, a finite window in which $\EZL>0.9$~bit at cancellation also suffices nearby.

To determine whether $\EZ$ can fall below $0.9$~bit, we need only check the two endpoint limits.
The stationary probability $\pi(0)$ is monotone or constant in $q_1$ (Appendix~\ref{app:bias-tests}), and $H(\pi)=h_2(\pi(0))$ is concave in $\pi(0)$.
The smaller endpoint limit of $H(\pi)$ is zero in 16 graphs and at least $h_2(1/3)\simeq0.918$~bit in the other 11.
In $g_{5061}$, the state switches at every step, so $H(\pi)=1$~bit for every $q_1$.
In $g_{1244}$, $S_{t+1}=X_t$ gives $H(\pi)=h_2(q_1)$.

\begin{table}[!t]
\caption{Observed scaling of the observation length per side required to reach $0.9$~bit.
The exponent $\alpha_V$ is the base-2 logarithm of the factor by which the length increases when the distance decreases from $1/32$ to $1/64$.
The distance is $|q_1-q_1^*|$ for the first row and the rare-input probability $r$ for the other two.
We calculate the observation lengths using Appendix~\ref{app:finite-excess}.}
\label{tab:observation-lengths}
\centering\small
\setlength{\tabcolsep}{3pt}
\begin{tabularx}{\columnwidth}{@{}>{\raggedright\arraybackslash}Xccc@{}}
\toprule
Setting & $\alpha_Y$ & $\alpha_Z$ & Graphs\\
\midrule
Interior cancellation & $1.98$--$2.01$ & $0$ & 27\\
\addlinespace
Rare input, uniform output\newline for the common input & $\simeq 2$ & $1.00$--$1.01$ & 18\\
\addlinespace
Rare input, constant output\newline for the common input & $1.00$--$1.02$ & $1.00$--$1.01$ & 28\\
\bottomrule
\end{tabularx}
\end{table}

\subsection{Observation lengths for nearly constant inputs}
\label{app:input-endpoints}
In both rare-input cases in Table~\ref{tab:observation-lengths}, only the rare input gives different output probabilities in the two states.
As in Appendix~\ref{app:input-drops}, each output tells us whether the state switches.
The joint observer can select the steps with the rare input directly.
If this input has probability $r$, the mean waiting time between these steps is $1/r$.

When the common input produces 0 and 1 with equal probability, neither output identifies the rare input.
The probabilities of output 1 in the two states differ by order $r$ around $1/2$.
As in Appendix~\ref{app:intermediate-gain}, detecting this small difference from outputs alone requires an observation length of order $r^{-2}$.

When the common input always produces the same output, observing the other output tells us that the rare input has occurred.
Such observations occur at a rate proportional to $r$.
In this case, both records show the same $r^{-1}$ scaling.

\end{document}

%% file: figures/illustrate_stochastic_io_information.tex
\begingroup%
\providecommand{\EY}{\mathcal{E}_Y}%
\providecommand{\EZ}{\mathcal{E}_Z}%
\providecommand{\Egain}{\mathcal{E}_{\mathrm{gain}}}%
\definecolor{sioInput}{HTML}{846716}%
\definecolor{sioInputShade}{HTML}{EED372}%
\definecolor{sioInputNode}{HTML}{FBF3D8}%
\definecolor{sioOutput}{HTML}{326D76}%
\definecolor{sioOutputShade}{HTML}{6FBEC7}%
\definecolor{sioOutputNode}{HTML}{DFF1F3}%
\definecolor{sioInk}{HTML}{20252B}%
\definecolor{sioTimeText}{HTML}{5F6871}%
\definecolor{sioDeviceEdge}{HTML}{303842}%
\definecolor{sioDeviceFill}{HTML}{FBFBFC}%
\definecolor{sioThoughtInput}{HTML}{A98223}%
\definecolor{sioThoughtOutput}{HTML}{288A96}%
%
\def\sioUnit{0.157692308bp}%
\def\sioPlotShift{10}%
\def\sioRecordShift{90}%
\def\sioObserverTop{590}%
\pgfdeclareverticalshading{sioCompactFourColors}{87.83461538bp}{%
  color(0bp)=(sioOutputShade);
  color(23.05174825bp)=(sioOutputShade);
  color(30.30878010bp)=(sioInputShade);
  color(52.82692308bp)=(sioInputShade)%
}%
\pgfdeclarehorizontalshading{sioCompactFourPastTint}{52.82692308bp}{%
  color(0bp)=(black);
  color(1.57692308bp)=(black);
  color(4.98791707bp)=(black!99.34);
  color(16.93897500bp)=(black!88.78);
  color(35.70363495bp)=(black!73.6);
  color(57.07109087bp)=(black!67.66);
  color(86.88846154bp)=(black!67)%
}%
\pgfdeclarehorizontalshading{sioCompactFourFutureTint}{52.82692308bp}{%
  color(0bp)=(black!80);
  color(27.65134616bp)=(black!80.4);
  color(47.40230769bp)=(black!84);
  color(64.78315384bp)=(black!93.2);
  color(75.84369231bp)=(black!99.6);
  color(79.00384616bp)=(black);
  color(80.58076923bp)=(black)%
}%
\pgfdeclarefading{sioCompactFourPast}{\pgfuseshading{sioCompactFourPastTint}}%
\pgfdeclarefading{sioCompactFourFuture}{\pgfuseshading{sioCompactFourFutureTint}}%
%
\def\sioMath#1#2{%
  \scalebox{#1}{\normalfont\fontsize{12pt}{14pt}\selectfont$\displaystyle #2$}%
}%
\def\sioHeading#1#2{%
  \scalebox{#1}{\rmfamily\fontseries{b}\upshape\fontsize{10pt}{12pt}\selectfont #2}%
}%
%
\def\sioObserver{%
  \begin{scope}[line cap=round, line join=round, line width=.329bp]
    \definecolor{sioObserverSkin}{HTML}{EAD3B7}
    \definecolor{sioObserverHair}{HTML}{806451}
    \definecolor{sioObserverShirt}{HTML}{A4C7BE}
    \definecolor{sioObserverEdge}{HTML}{40352E}
    \definecolor{sioObserverEye}{HTML}{292622}
    \path[fill=sioObserverSkin, draw=sioObserverEdge]
      (19.828,9.777)
      .. controls (20.605,9.465) and (21.074,9.699) .. (21.461,10.324)
      .. controls (21.852,10.871) and (22.008,11.574) .. (22.316,12.043)
      .. controls (22.707,12.512) and (23.406,12.512) .. (23.406,12.902)
      .. controls (23.406,13.137) and (23.172,13.375) .. (22.707,13.609)
      .. controls (22.707,14.469) and (22.395,15.172) .. (21.852,15.719)
      .. controls (21.383,16.266) and (20.684,16.266) .. (19.984,16.188)
      -- (19.828,17.203)
      -- (16.953,16.969)
      -- (17.262,15.328)
      -- (16.797,13.688)
      .. controls (16.328,13.219) and (16.484,12.277) .. (17.027,12.121)
      .. controls (17.418,11.965) and (17.809,12.121) .. (18.117,12.512)
      .. controls (18.973,11.887) and (19.672,10.871) .. (19.828,9.777)
      -- cycle;
    \path[fill=sioObserverHair, draw=sioObserverEdge]
      (21.695,10.793)
      .. controls (21.305,10.09) and (20.918,9.699) .. (20.527,9.777)
      .. controls (20.062,9.855) and (20.297,10.637) .. (19.363,11.652)
      .. controls (18.816,12.199) and (18.508,12.512) .. (18.117,12.668)
      .. controls (17.73,12.277) and (17.34,12.121) .. (17.027,12.355)
      .. controls (16.484,12.668) and (16.484,13.297) .. (16.797,13.766)
      .. controls (16.953,14) and (17.262,14.234) .. (17.652,14.312)
      .. controls (17.496,15.172) and (17.105,15.719) .. (16.484,15.641)
      .. controls (15.473,15.484) and (14.695,14.625) .. (14.23,13.609)
      .. controls (13.605,12.355) and (13.762,10.949) .. (14.461,9.855)
      .. controls (15.242,8.684) and (16.719,7.98) .. (17.961,8.059)
      .. controls (19.594,8.059) and (20.996,8.996) .. (21.695,10.793)
      -- cycle;
    \path[fill=sioObserverShirt]
      (14.461,20.094)
      .. controls (14.852,18.688) and (15.707,17.594) .. (16.797,17.047)
      .. controls (17.262,16.734) and (18.273,16.891) .. (19.285,16.969)
      .. controls (20.684,17.125) and (21.773,18.375) .. (22.473,20.094)
      -- cycle;
    \path[draw=sioObserverEdge]
      (14.461,20.094)
      .. controls (14.852,18.688) and (15.707,17.594) .. (16.797,17.047)
      .. controls (17.262,16.734) and (18.273,16.891) .. (19.285,16.969)
      .. controls (20.684,17.125) and (21.773,18.375) .. (22.473,20.094);
    \path[fill=sioObserverEye]
      (21.586,12.121)
      .. controls (21.586,12.277) and (21.461,12.402) .. (21.305,12.402)
      .. controls (21.152,12.402) and (21.027,12.277) .. (21.027,12.121)
      .. controls (21.027,11.969) and (21.152,11.844) .. (21.305,11.844)
      .. controls (21.461,11.844) and (21.586,11.969) .. (21.586,12.121)
      -- cycle;
    \path[draw=sioObserverEdge, line width=.265bp]
      (21.152,14.312)
      .. controls (21.461,14.57) and (21.797,14.648) .. (22.16,14.547);
  \end{scope}%
}%
\def\sioThoughtBubble{%
  \begin{scope}[line cap=round, line join=round]
    \definecolor{sioBubbleEdge}{HTML}{757878}
    \definecolor{sioBubbleFill}{HTML}{FAFCFC}
    \path[draw=sioBubbleEdge, line width=.388bp]
      (29.781,6.262)
      .. controls (30.016,4.777) and (31.105,3.602) .. (32.738,2.977)
      .. controls (33.828,2.586) and (34.836,2.508) .. (35.77,2.586)
      .. controls (37.25,1.414) and (39.039,0.867) .. (40.594,0.945)
      .. controls (41.914,0.945) and (43.004,1.18) .. (44.094,1.727)
      .. controls (45.57,0.945) and (47.203,0.633) .. (48.68,0.789)
      .. controls (50.391,0.867) and (51.637,1.414) .. (52.801,2.195)
      .. controls (54.98,1.805) and (56.848,2.195) .. (58.168,3.055)
      .. controls (58.711,3.289) and (58.945,3.68) .. (59.258,3.914)
      .. controls (60.266,4.305) and (61.047,5.324) .. (61.824,6.652)
      .. controls (63.066,8.059) and (63.066,10.324) .. (61.902,11.73)
      .. controls (61.199,12.512) and (60.344,13.609) .. (59.023,13.922)
      .. controls (58.246,15.719) and (55.68,16.5) .. (52.723,15.875)
      .. controls (50.156,17.438) and (47.047,17.75) .. (44.246,16.109)
      .. controls (41.68,17.516) and (38.648,17.516) .. (35.926,15.562)
      .. controls (33.516,16.266) and (31.418,15.562) .. (30.484,14.156)
      .. controls (30.094,13.531) and (29.859,12.98) .. (29.781,12.355)
      .. controls (28.617,11.887) and (27.996,10.715) .. (27.996,9.387)
      .. controls (27.996,8.137) and (28.617,7.043) .. (29.781,6.262)
      -- cycle;
    \path[fill=sioBubbleFill, draw=sioBubbleEdge, line width=.283bp]
      (24.559,11.73)
      .. controls (24.559,11.938) and (24.391,12.105) .. (24.184,12.105)
      .. controls (23.977,12.105) and (23.812,11.938) .. (23.812,11.73)
      .. controls (23.812,11.523) and (23.977,11.355) .. (24.184,11.355)
      .. controls (24.391,11.355) and (24.559,11.523) .. (24.559,11.73)
      -- cycle;
    \path[fill=sioBubbleFill, draw=sioBubbleEdge, line width=.283bp]
      (25.965,11.184)
      .. controls (25.965,11.441) and (25.758,11.645) .. (25.504,11.645)
      .. controls (25.25,11.645) and (25.047,11.441) .. (25.047,11.184)
      .. controls (25.047,10.93) and (25.25,10.723) .. (25.504,10.723)
      .. controls (25.758,10.723) and (25.965,10.93) .. (25.965,11.184)
      -- cycle;
    \path[fill=sioBubbleFill, draw=sioBubbleEdge, line width=.283bp]
      (27.59,10.637)
      .. controls (27.59,10.973) and (27.32,11.246) .. (26.984,11.246)
      .. controls (26.648,11.246) and (26.379,10.973) .. (26.379,10.637)
      .. controls (26.379,10.301) and (26.648,10.027) .. (26.984,10.027)
      .. controls (27.32,10.027) and (27.59,10.301) .. (27.59,10.637)
      -- cycle;
  \end{scope}%
}%
%
\def\sioThoughtRecord#1#2#3{%
  \begin{scope}[shift={(0,#1)}, line width=0.38bp, line cap=round]
    \shade[left color=white, right color=#3!33!white]
      (33.4,-3.2) rectangle (49.2475,3.2);
    \shade[left color=#3!19!white, right color=white]
      (49.5825,-3.2) rectangle (57.08,3.2);
    \draw[#2] (31.96,0) -- (49,0);
    \draw[#2!54!white] (49,0) -- (53.58,0)
      (54.36,0) -- (54.98,0) (55.53,0) -- (56.15,0);
    \foreach \sioDot in {35.54,41.14,46.90} {
      \filldraw[draw=#2, fill=white] (\sioDot,0) circle[radius=1.12bp];
    }
    \filldraw[draw=#2!54!white, fill=white] (52.49,0) circle[radius=1.12bp];
  \end{scope}%
}%
\begin{tikzpicture}[
  x=\sioUnit, y=-\sioUnit,
  every node/.style={inner sep=0pt, outer sep=0pt, text=sioInk},
  stream/.style={line width=0.47307692bp},
  continuation/.style={
    stream, dash pattern=on 2.20769231bp off 1.10384615bp,
    dash phase=2.20769231bp, draw opacity=0.75
  },
  observation/.style={line width=0.42576923bp},
  panel label/.style={anchor=base west, font=\normalfont\fontsize{8pt}{9pt}\selectfont},
  device arrow/.style={draw=sioInk, line width=0.34692308bp}
]
  \fill[white] (200,98) rectangle (1370,759);

  \begin{scope}[shift={(\sioPlotShift,0)}]
  \node[anchor=base, text=sioTimeText] at (620,144) {\sioHeading{0.69644808}{Past}};
  \node[anchor=base, text=sioTimeText] at (1070,144) {\sioHeading{0.69644808}{Future}};
  \draw[sioInk,line width=0.29961538bp] (337,179) -- (1318,179);
  \fill[sioInk] (1305,173) -- (1318,179) -- (1305,185) -- cycle;
  \node at (1348,178) {\sioMath{0.69249099}{t}};

  \begin{scope}[shift={(0,\sioRecordShift)}]
  \foreach \sioMask/\sioCenter/\sioLeft/\sioRight in {
    sioCompactFourPast/570.5/300/839, sioCompactFourFuture/1099.5/851/1350
  } {
    \begin{scope}
      \clip (\sioLeft,105) rectangle (\sioRight,440);
      \pgfsetfading{\sioMask}{%
        \pgftransformshift{\pgfpointxy{\sioCenter+\sioPlotShift}{272.5+\sioRecordShift}}%
      }
      \pgftext[at={\pgfpointxy{\sioCenter}{272.5}}]{\pgfuseshading{sioCompactFourColors}}
    \end{scope}
  }

  \foreach \sioRow/\sioColor in {200/sioInput,360/sioOutput} {
    \draw[stream,\sioColor] (400,\sioRow) -- (1290,\sioRow);
    \draw[continuation,\sioColor] (400,\sioRow) -- (337,\sioRow);
    \draw[continuation,\sioColor] (1290,\sioRow) -- (1353,\sioRow);
  }
  \foreach \sioX/\sioIndex in {470/{t-3},620/{t-2},770/{t-1},920/t,1070/{t+1},1220/{t+2}} {
    \filldraw[observation,draw=sioInput,fill=sioInputNode]
      (\sioX,200) circle[radius=1.81346154bp];
    \filldraw[observation,draw=sioOutput,fill=sioOutputNode]
      (\sioX,360) circle[radius=1.81346154bp];
    \node at (\sioX,155) {\sioMath{0.60675401}{X_{\sioIndex}}};
    \node at (\sioX,405) {\sioMath{0.60675401}{Y_{\sioIndex}}};
  }

  \draw[device arrow] (920,211.5) -- (920,238);
  \fill[sioInk] (915,227) -- (920,238) -- (925,227) -- cycle;
  \filldraw[draw=sioDeviceEdge, fill=sioDeviceFill,
    line width=0.33115385bp, rounded corners=3.15384615bp,
    dash pattern=on 2.20769231bp off 1.10384615bp]
    (770,238) rectangle (1070,322);
  \node at (841,280) {\sioMath{0.58037340}{S_t}};
  \draw[device arrow] (880,280) -- (960,280);
  \fill[sioInk] (949,275) -- (960,280) -- (949,285) -- cycle;
  \node at (1015,280) {\sioMath{0.58037340}{S_{t+1}}};
  \draw[device arrow] (920,322) -- (920,348.5);
  \fill[sioInk] (915,337.5) -- (920,348.5) -- (925,337.5) -- cycle;

  \end{scope}
  \end{scope}

  \node[anchor=base east, text=sioInput] at (324,{174+\sioRecordShift}) {\sioHeading{0.69644808}{Input}};
  \node[anchor=base east, text=sioOutput] at (324,{415+\sioRecordShift}) {\sioHeading{0.69644808}{Output}};

  \begin{scope}[shift={(200,\sioObserverTop)}, x=1.16769231bp, y=-1.16769231bp]
    \sioObserver
    \sioThoughtBubble
    \sioThoughtRecord{8.83}{sioThoughtOutput}{sioOutputShade}
    \node[text=black] at (59.25,9.05) {\sioMath{0.56}{?}};
    \node[anchor=base, text=black] at (29.2,20.1) {\sioMath{0.65}{\EY}};

    \draw[sioTimeText, line width=0.82bp, line cap=round] (69.4,12.65) -- (87.6,12.65);
    \fill[sioTimeText] (85.9,10.95) -- (89.4,12.65) -- (85.9,14.35) -- cycle;
    \node[anchor=base, text=black] at (79.4,10.2) {\sioMath{0.65}{+X}};
    \node[anchor=base, text=black] at (79.4,20.1) {\sioMath{0.65}{\Egain}};

    \begin{scope}[shift={(80.863,0)}]
      \sioObserver
      \sioThoughtBubble
      \sioThoughtRecord{6.34}{sioThoughtInput}{sioInputShade}
      \sioThoughtRecord{11.97}{sioThoughtOutput}{sioOutputShade}
      \node[text=black] at (59.25,9.05) {\sioMath{0.56}{?}};
      \node[anchor=base, text=black] at (29.2,20.1) {\sioMath{0.65}{\EZ}};
    \end{scope}
  \end{scope}

  \node[panel label] at (174,151) {(a)};
  \node[panel label] at (174,{\sioObserverTop+42}) {(b)};

  \pgfresetboundingbox
  \path[use as bounding box] (200,98) rectangle (1370,759);
\end{tikzpicture}%
\endgroup%

%% file: main.bbl
\begin{thebibliography}{52}
\interlinepenalty=10000
\bibitem{li2010}
T. Li, S. Kheifets, D. Medellin, and M. G. Raizen, Measurement of the instantaneous velocity of a Brownian particle, Science \textbf{328}, 1673 (2010).

\bibitem{shapiro2005}
N. M. Shapiro, M. Campillo, L. Stehly, and M. H. Ritzwoller, High-resolution surface-wave tomography from ambient seismic noise, Science \textbf{307}, 1615 (2005).

\bibitem{duvall1993}
T. L. Duvall, Jr., S. M. Jefferies, J. W. Harvey, and M. A. Pomerantz, Time--distance helioseismology, Nature \textbf{362}, 430 (1993).

\bibitem{brunner2014}
N. Brunner, D. Cavalcanti, S. Pironio, V. Scarani, and S. Wehner, Bell nonlocality, Rev. Mod. Phys. \textbf{86}, 419 (2014).

\bibitem{weihs1998}
G. Weihs, T. Jennewein, C. Simon, H. Weinfurter, and A. Zeilinger, Violation of Bell's inequality under strict Einstein locality conditions, Phys. Rev. Lett. \textbf{81}, 5039 (1998).

\bibitem{leupold2018}
F. M. Leupold, M. Malinowski, C. Zhang, V. Negnevitsky, A. Cabello, J. Alonso, and J. P. Home, Sustained state-independent quantum contextual correlations from a single ion, Phys. Rev. Lett. \textbf{120}, 180401 (2018).

\bibitem{bialek1991}
W. Bialek, F. Rieke, R. R. de Ruyter van Steveninck, and D. Warland, Reading a neural code, Science \textbf{252}, 1854 (1991).

\bibitem{palmer2015}
S. E. Palmer, O. Marre, M. J. Berry II, and W. Bialek, Predictive information in a sensory population, Proc. Natl. Acad. Sci. U.S.A. \textbf{112}, 6908 (2015).

\bibitem{sutton2018}
R. S. Sutton and A. G. Barto, \textit{Reinforcement Learning: An Introduction}, 2nd ed. (MIT Press, Cambridge, MA, 2018).

\bibitem{shannon1951}
C. E. Shannon, Prediction and entropy of printed English, Bell Syst. Tech. J. \textbf{30}, 50 (1951).

\bibitem{shaw1984}
R. Shaw, \textit{The Dripping Faucet as a Model Chaotic System} (Aerial Press, Santa Cruz, CA, 1984).

\bibitem{marzen2015}
S. E. Marzen, M. R. DeWeese, and J. P. Crutchfield, Time resolution dependence of information measures for spiking neurons: Scaling and universality, Front. Comput. Neurosci. \textbf{9}, 105 (2015).

\bibitem{grassberger1986a}
P. Grassberger, Toward a quantitative theory of self-generated complexity, Int. J. Theor. Phys. \textbf{25}, 907 (1986).

\bibitem{grassberger1986b}
P. Grassberger, How to measure self-generated complexity, Physica A \textbf{140}, 319 (1986).

\bibitem{crutchfieldfeldman1997}
J. P. Crutchfield and D. P. Feldman, Statistical complexity of simple one-dimensional spin systems, Phys. Rev. E \textbf{55}, R1239 (1997).

\bibitem{crutchfieldyoung1989}
J. P. Crutchfield and K. Young, Inferring statistical complexity, Phys. Rev. Lett. \textbf{63}, 105 (1989).


\bibitem{shalizi2001}
C. R. Shalizi and J. P. Crutchfield, Computational mechanics: Pattern and prediction, structure and simplicity, J. Stat. Phys. \textbf{104}, 817 (2001).

\bibitem{bialektishby1999}
W. Bialek and N. Tishby, Predictive information, \href{https://arxiv.org/abs/cond-mat/9902341}{arXiv:cond-mat/9902341} (1999).

\bibitem{bialek2001}
W. Bialek, I. Nemenman, and N. Tishby, Predictability, complexity, and learning, Neural Comput. \textbf{13}, 2409 (2001).

\bibitem{futrellhahn2026}
R. Futrell and M. Hahn, Linguistic structure from a bottleneck on sequential information processing, Nat. Hum. Behav. \textbf{10}, 589 (2026).

\bibitem{still2012}
S. Still, D. A. Sivak, A. J. Bell, and G. E. Crooks, Thermodynamics of prediction, Phys. Rev. Lett. \textbf{109}, 120604 (2012).

\bibitem{marzen2020}
S. E. Marzen and J. P. Crutchfield, Prediction and dissipation in nonequilibrium molecular sensors: Conditionally Markovian channels driven by memoryful environments, Bull. Math. Biol. \textbf{82}, 25 (2020).

\bibitem{lee2023}
K.-H. Lee, T. Xiao, A. Li, P. Wohlhart, I. Fischer, and Y. Lu, PI-QT-Opt: Predictive information improves multi-task robotic reinforcement learning at scale, in \textit{Proceedings of the 6th Conference on Robot Learning}, \href{https://proceedings.mlr.press/v205/lee23a.html}{Proc. Mach. Learn. Res. \textbf{205}, 1696--1707 (2023)}.

\bibitem{coverthomas2006}
T. M. Cover and J. A. Thomas, \textit{Elements of Information Theory}, 2nd ed. (Wiley, Hoboken, NJ, 2006).

\bibitem{barnett2015}
N. Barnett and J. P. Crutchfield, Computational mechanics of input-output processes: Structured transformations and the $\epsilon$-transducer, J. Stat. Phys. \textbf{161}, 404 (2015).

\bibitem{thompson2017}
J. Thompson, A. J. P. Garner, V. Vedral, and M. Gu, Using quantum theory to simplify input-output processes, npj Quantum Inf. \textbf{3}, 6 (2017).


\bibitem{crutchfieldfeldman2003}
J. P. Crutchfield and D. P. Feldman, Regularities unseen, randomness observed: Levels of entropy convergence, Chaos \textbf{13}, 25 (2003).


\bibitem{laugrassberger2013}
H. W. Lau and P. Grassberger, Information theoretic aspects of the two-dimensional Ising model, Phys. Rev. E \textbf{87}, 022128 (2013).

\bibitem{james2016}
R. G. James, N. Barnett, and J. P. Crutchfield, Information flows? A critique of transfer entropies, Phys. Rev. Lett. \textbf{116}, 238701 (2016).



\bibitem{martius2015}
G. Martius and E. Olbrich, Quantifying emergent behavior of autonomous robots, Entropy \textbf{17}, 7266 (2015).

\bibitem{ghafari2025}
F. Ghafari, M. Gu, J. Ho, J. Thompson, W. Y. Suen, H. M. Wiseman, and G. J. Pryde, Error-tolerant witnessing of divergences in classical and quantum statistical complexity, Quantum Sci. Technol. \textbf{10}, 035040 (2025).

\bibitem{kienker1989}
P. Kienker, Equivalence of aggregated Markov models of ion-channel gating, Proc. R. Soc. London, Ser. B \textbf{236}, 269 (1989).

\bibitem{lucente2022}
D. Lucente, A. Baldassarri, A. Puglisi, A. Vulpiani, and M. Viale, Inference of time irreversibility from incomplete information: Linear systems and its pitfalls, Phys. Rev. Research \textbf{4}, 043103 (2022).

\bibitem{riecherscrutchfield2018}
P. M. Riechers and J. P. Crutchfield, Spectral simplicity of apparent complexity. II. Exact complexities and complexity spectra, Chaos \textbf{28}, 033116 (2018).



\bibitem{suen2022}
W. Y. Suen, T. J. Elliott, J. Thompson, A. J. P. Garner, J. R. Mahoney, V. Vedral, and M. Gu, Surveying structural complexity in quantum many-body systems, J. Stat. Phys. \textbf{187}, 4 (2022).

\bibitem{kechrimparis2025}
S. Kechrimparis, N. Barnett, M. Gu, and H. Kwon, How quantum agents can change which strategies are more complex, \href{https://arxiv.org/abs/2508.08092v1}{arXiv:2508.08092v1}.

\bibitem{shannon1948}
C. E. Shannon, A mathematical theory of communication, Bell Syst. Tech. J. \textbf{27}, 379 (1948); \textbf{27}, 623 (1948).

\bibitem{crutchfield2010}
J. P. Crutchfield, C. J. Ellison, R. G. James, and J. R. Mahoney, Synchronization and control in intrinsic and designed computation: An information-theoretic analysis of competing models of stochastic computation, Chaos \textbf{20}, 037105 (2010).


\bibitem{gaines1977}
B. R. Gaines, System identification, approximation and complexity, Int. J. Gen. Syst. \textbf{3}, 145 (1977).


\bibitem{strelioff2014}
C. C. Strelioff and J. P. Crutchfield, Bayesian structural inference for hidden processes, Phys. Rev. E \textbf{89}, 042119 (2014).

\bibitem{aguirre2018}
L. Aguirre, Finitary process evolution I: Information geometry of configuration space and the process-replicator dynamics, \href{https://arxiv.org/abs/1807.04704v2}{arXiv:1807.04704v2}.

\bibitem{mealy1955}
G. H. Mealy, A method for synthesizing sequential circuits, Bell Syst. Tech. J. \textbf{34}, 1045 (1955).

\bibitem{riecherselliott2025}
P. M. Riechers and T. J. Elliott, Identifiability and minimality bounds of quantum and post-quantum models of classical stochastic processes, \href{https://arxiv.org/abs/2509.03004v1}{arXiv:2509.03004v1}.



\bibitem{johnson2024}
B. D. Johnson, J. P. Crutchfield, C. J. Ellison, and C. S. McTague, Enumerating finitary processes, Entropy \textbf{26}, 1105 (2024).

\bibitem{feldman2008}
D. P. Feldman, C. S. McTague, and J. P. Crutchfield, The organization of intrinsic computation: Complexity-entropy diagrams and the diversity of natural information processing, Chaos \textbf{18}, 043106 (2008).

\bibitem{tzeng1992}
W.-G. Tzeng, A polynomial-time algorithm for the equivalence of probabilistic automata, SIAM J. Comput. \textbf{21}, 216--227 (1992).

\bibitem{kiefer2020}
S. Kiefer, Notes on equivalence and minimization of weighted automata, \href{https://arxiv.org/abs/2009.01217}{arXiv:2009.01217} (2020).




\bibitem{travers2025}
N. F. Travers and J. P. Crutchfield, Equivalence of history and generator $\epsilon$-machines, Symmetry \textbf{17}, 78 (2025).

\bibitem{fisherbarber1972}
M. E. Fisher and M. N. Barber, Scaling theory for finite-size effects in the critical region, Phys. Rev. Lett. \textbf{28}, 1516 (1972).


\bibitem{estevezrams2017}
E. Estevez-Rams, R. Lora-Serrano, A. Penton-Madrigal, and M. Nespolo, Extrinsic faulting in 3C close-packed crystal structures: Computational mechanics analysis, Acta Crystallogr. A \textbf{73}, 449 (2017).

\bibitem{morawski2025}
M. Morawski, A. Despr\'es, and R. Rehm, How patterns dictate learnability in sequential data, in \href{https://doi.org/10.52202/085713-0799}{\textit{Advances in Neural Information Processing Systems} \textbf{38}} (2025), pp. 26854--26889.
\bibitem{gu2012}
M. Gu, K. Wiesner, E. Rieper, and V. Vedral, Quantum mechanics can reduce the complexity of classical models, Nat. Commun. \textbf{3}, 762 (2012).

\bibitem{palsson2017}
M. S. Palsson, M. Gu, J. Ho, H. M. Wiseman, and G. J. Pryde, Experimentally modeling stochastic processes with less memory by the use of a quantum processor, Sci. Adv. \textbf{3}, e1601302 (2017).

\bibitem{binder2018}
F. C. Binder, J. Thompson, and M. Gu, Practical unitary simulator for non-Markovian complex processes, Phys. Rev. Lett. \textbf{120}, 240502 (2018).

\bibitem{ghafaritrajectories2019}
F. Ghafari, N. Tischler, C. Di Franco, J. Thompson, M. Gu, and G. J. Pryde, Interfering trajectories in experimental quantum-enhanced stochastic simulation, Nat. Commun. \textbf{10}, 1630 (2019).

\bibitem{elliott2022}
T. J. Elliott, M. Gu, A. J. P. Garner, and J. Thompson, Quantum adaptive agents with efficient long-term memories, Phys. Rev. X \textbf{12}, 011007 (2022).

\bibitem{holevo1973}
A. S. Holevo, Bounds for the quantity of information transmitted by a quantum communication channel, Probl. Inf. Transm. \textbf{9}, 177 (1973).

\bibitem{cabello2018}
A. Cabello, M. Gu, O. G\"uhne, and Z.-P. Xu, Optimal classical simulation of state-independent quantum contextuality, Phys. Rev. Lett. \textbf{120}, 130401 (2018).


\bibitem{yang2020distinguishability}
C. Yang, F. C. Binder, M. Gu, and T. J. Elliott, Measures of distinguishability between stochastic processes, Phys. Rev. E \textbf{101}, 062137 (2020).


\bibitem{almeida2007}
M. Almeida, N. Moreira, and R. Reis, Enumeration and generation with a string automata representation, Theor. Comput. Sci. \textbf{387}, 93 (2007).

\bibitem{mckay1998}
B. D. McKay, Isomorph-free exhaustive generation, J. Algorithms \textbf{26}, 306 (1998).


\bibitem{jurgens2020}
A. M. Jurgens and J. P. Crutchfield, Functional thermodynamics of Maxwellian ratchets: Constructing and deconstructing patterns, randomizing and derandomizing behaviors, Phys. Rev. Research \textbf{2}, 033334 (2020).

\bibitem{crutchfieldellisonriechers2016}
J. P. Crutchfield, C. J. Ellison, and P. M. Riechers, Exact complexity: The spectral decomposition of intrinsic computation, Phys. Lett. A \textbf{380}, 998 (2016).

\bibitem{berruttrefethen2004}
J.-P. Berrut and L. N. Trefethen, Barycentric Lagrange interpolation, SIAM Rev. \textbf{46}, 501 (2004).

\bibitem{trefethen2019}
L. N. Trefethen, \textit{Approximation Theory and Approximation Practice}, extended ed. (SIAM, Philadelphia, 2019).
\end{thebibliography}
